\documentclass[fleqn,usenatbib]{mnras}

\usepackage{newtxtext,newtxmath}

\usepackage[T1]{fontenc}
\usepackage{anyfontsize}

\DeclareRobustCommand{\VAN}[3]{#2}
\let\VANthebibliography\thebibliography
\def\thebibliography{\DeclareRobustCommand{\VAN}[3]{##3}\VANthebibliography}

\usepackage{graphicx}	
\usepackage{amsmath}	
\usepackage{threeparttable}
\usepackage{multirow} 
\usepackage{bm}
\usepackage{caption}

\definecolor{amaranth}{rgb}{0.9, 0.17, 0.31}

\title[Auroral Heating and Chemistry]{Atmospheric Thermal Structure and Chemistry of the Auroral Ultracool Dwarf LSR J1835+3259 II: Time-Resolved Retrievals with JWST/NIRISS-SOSS}

\author[Fei Wang et al.]{
Fei Wang,$^{1}$\thanks{E-mail: f.wang5@herts.ac.uk}
Ben Burningham,$^{1}$
Stuart Littlefair,$^{2}$
Eleanor Pike,$^{2}$
J. Sebastian Pineda $^{3}$
\\
$^{1}$Department of Physics, Astronomy and Mathematics, University of Hertfordshire, AL10 9AB, Hatfield, UK\\
$^{2}$Astrophysics Research Cluster, School of Mathematical and Physical Sciences, University of Sheffield, Sheffield, S3 7RH, UK\\
$^{3}$Laboratory for Atmospheric and Space Physics, 3665 Discovery Drive Boulder, CO 80303, USA}

\date{Accepted XXX. Received YYY; in original form ZZZ}

\pubyear{\the\year{}}

\begin{document}
\label{firstpage}
\pagerange{\pageref{firstpage}--\pageref{lastpage}}
\maketitle

\begin{abstract}
We present a time-resolved atmospheric retrieval analysis of the auroral brown dwarf LSR~J1835 + 3259 using JWST/NIRISS-SOSS spectroscopy. Extending previous studies that focused only on the extrema spectra, we perform time-resolved retrievals on the full time-series dataset with \texttt{Tempawral} to investigate the origin of rotational variability. Our results show that the variability is best explained by a combination of potentially auroral processes in the upper atmosphere and cloud dynamics at depth. We detect a $\sim$110~K temperature perturbation in the upper atmosphere (extending from $\sim 10^{-4}$ to $\sim 10^{-1}$~bar) accompanied by co-evolving changes in $\mathrm{H}^{-}$ abundance of  
$\Delta \log(\mathrm{H}^{-}) = 1.98^{+0.005}_{-0.003}$ dex. The abundance $\mathrm{H}^{-}$ deviates significantly from the predictions of the grid-model, suggesting an additional origin beyond temperature variation alone. The in-phase relationship between temperature and $\mathrm{H}^{-}$ strongly suggests a common origin, consistent with the energy deposition of precipitating auroral electrons, while confirming this interpretation requires further coupled calculations of atmospheric heating and $\mathrm{H}^{-}$ chemistry. In a deeper atmosphere, the variability is driven by changes in the optical thickness and vertical structure of the cloud, while the cloud fraction remains nearly constant. These variations shift the vertical location of photosphere, producing correlated chemical signatures: $\mathrm{TiO}$ varies in phase with cloud opacity, whereas $\mathrm{FeH}$ varies in anti-phase. Other species show weaker variability, including alkalis at the $\sim$0.1~dex level and minimal variation in $\mathrm{H_2O}$. This work demonstrates the phase relationships among atmospheric parameters revealed by time-resolved retrievals can help disentangle the thermal, chemical, and cloud processes shaping variability in ultracool dwarfs.

\end{abstract}




\section{Introduction}


Ultracool dwarfs (UCDs) are substellar objects with spectral types later than M7V, spanning effective temperatures from approximately 2700 K at the end of the stellar main sequence down to $\sim$200 K, encompassing the coldest known Y dwarfs. 
UCDs are generally rapid rotators, with rotation periods of 1 to 20 hours \citep{osorio2006spectroscopic,snellen2014fast,bryan2020worlds,tannock2021weather,vos2022let}. Time-resolved observations from optical to mid-infrared wavelengths have shown that variability is ubiquitous and often large in amplitude across nearly all spectral types \citep{apai2013hst,radigan2014independent,metchev2015weather,apai2017zones,manjavacas2017cloud,lew2020cloud,zhou2020spectral,vos2022let,cushing2016first,leggett2016observed}. This variability provides a powerful probe of atmospheric structure and dynamics in substellar objects.


Several physical mechanisms have been proposed to explain this variability. Patchy clouds are widely considered the dominant driver, particularly across the L/T transition \citep{radigan2014independent}. Additional contributors include temperature perturbations or hotspots \citep{robinson2014temperature} and thermochemical instabilities \citep{tremblin2016cloudless}. These processes are generally associated with atmospheric dynamics such as convective mixing and cloud radiative feedback \citep{zhang2014atmospheric,tan2021atmospheric}. Auroral processes represent a fundamentally different mechanism. As found in Jupiter, instead of redistributing emergent flux, aurorae involve the deposition of external energy by magnetospheric electron beams into the upper atmosphere \citep{pineda2017panchromatic,sinclair2017jupiter,sinclair2018jupiter,rodriguez2024temperature,zuckerman2026simulations}. This process can drive localized heating, modify the thermal structure, and induce non-equilibrium chemistry \citep{hallinan2015magnetospherically}. As a result, auroral variability can produce observational signatures that are difficult to reproduce with cloud-driven processes alone.


In ultracool dwarfs (UCDs), auroral processes are thought to arise from magnetospheric current systems that accelerate electrons into the upper atmosphere, analogous to those observed in Jupiter \citep{nichols2012origin}. These electrons can produce polarized radio emission as well as optical and infrared auroral signatures, including H$\alpha$ emission and molecular tracers such as H$_3^+$ \citep{hallinan2015magnetospherically,gibbs2022limits,pineda2024impact}. Collisional processes may also enhance the abundance of H$^{-}$, thereby modifying continuum opacity. Auroral energy deposition can heat the upper atmosphere and generate temperature inversions or isothermal layers in the low-pressure regime. Such inversions directly affect the emergent spectrum and provide a key diagnostic of auroral activity. Evidence for this process has been reported in CWISEP J193518.59-154620.3 \citep{faherty2024methane} and SIMP J01365663+0933473, where a temperature inversion has been linked to auroral heating \citep{kao2016auroral,kao2018strongest,morley2014spectral,mccarthy2025jwst,nasedkin2025jwst}. As these auroral regions rotate in and out of view, they are expected to produce time-dependent spectroscopic variability. These features are consistent with auroral heating via electron precipitation, analogous to processes observed in the Solar System (e.g., \citealt{nichols2025dynamic}). However, these objects lie at the cooler end of the UCD population. Whether similar auroral processes operate in warmer atmospheres, and how their observational signatures depend on atmospheric conditions, remain open questions.

LSR~J1835+3259 is a particularly well-suited target to address these questions. It is one of the best-characterized auroral ultracool dwarfs, exhibiting radio and H$\alpha$ emission attributed to magnetospheric activity and auroral electron precipitation \citep{hallinan2015magnetospherically}. This nearby M8.5 dwarf lies at a distance of approximately 5.69~pc \citep{kao2023resolved}. Semi-empirical estimates yield an effective temperature of $T_{\rm eff}=2316\pm51$~K, a mass of $77\pm10\,M_{\rm Jup}$, and a radius of $1.07\pm0.05\,R_{\rm Jup}$, assuming a field age of 0.5--10~Gyr \citep{filippazzo2015fundamental}. Although its age remains uncertain, these estimates place it close to the hydrogen-burning limit separating low-mass stars from brown dwarfs. Its rapid rotation period of approximately 2.84~h and inferred nearly equator-on orientation ($i\approx90^\circ$) make it particularly favourable for rotationally resolved spectroscopic monitoring \citep{hallinan2015magnetospherically,kao2023resolved}. It therefore provides an opportunity to investigate auroral atmospheric processes in a warmer regime than previously studied JWST auroral candidates.


In Paper I \citep{Wang2026b}, we analyzed the extreme variability states of LSR~J1835+3259 using JWST/Near Infrared Imager and Slitless Spectrograph (NIRISS) time-series spectra covering 1 to 2.8 $\mu$m. Comparative retrieval analysis between the extreme-amplitude spectra suggests that small variations in upper-atmosphere temperature, cloud structure, and the abundances of alkalis, TiO, and FeH collectively contribute to the observed spectral variability.However, retrievals on just two spectra cannot capture the full temporal evolution of the atmosphere. In this work, we extend the analysis to the full time series. Using time-resolved atmospheric retrievals, we track the evolution of thermal structure and chemical composition with rotation. Our goal is to test whether auroral energy deposition can consistently explain the observed variability and to quantify how aurora-induced signatures evolve over a rotational cycle.


Section~\ref{sec:data} describes the JWST/NIRISS-SOSS observations of LSR~J1835+3259 and the data post-processing, including wavelength alignment. In Section~\ref{sec:tempawral}, we provide an overview of the \texttt{Tempawral} code and outline the methodology adopted in this study. Section~\ref{sec:result} presents the time-resolved atmospheric retrieval results from the near-infrared time-series data. In Section~\ref{sec:dis}, we discuss the evolution and interplay of atmospheric properties, including thermal structure, chemical composition, and cloud distributions. Section~\ref{auroral} discusses the link between retrieved variability and auroral process. Finally, Section~\ref{sec:sum} summarizes the main conclusions of this work.

\section{Wavelength alignment of LSR~J1835+3259 JWST/NIRISS-SOSS time-series spectra}\label{sec:data}

The near-infrared time-series dataset of LSR~J1835+3259 was obtained as part of the JWST Cycle 1 observing program (Program ID: 1874; PI: Littlefair). Observations were carried out using the Near Infrared Imager and Slitless Spectrograph in Single Object Slitless Spectroscopy mode (NIRISS/SOSS). This mode provides continuous wavelength coverage from 0.6 to 2.8 $\mu$m at a resolving power of $R \sim 700$ at 1.4 $\mu$m. A total of 475 spectra were obtained (see \citealt{pike2026jwst} for details of the data reduction), covering approximately 1.2 rotational cycles of the target. The variability amplitude is extremely small, with maximum deviations of $\sim$0.5\% from the mean spectrum. 

In this extremely low-variability regime, residual wavelength jitter between individual exposures becomes a significant source of systematic noise. Although all spectra are calibrated onto a common wavelength grid, small wavelength offsets can remain from one exposure to the next. Consequently, while each spectrum is evaluated at the same wavelength points ($\lambda_i$), the intrinsic spectral features may correspond to slightly shifted realizations of the underlying spectrum, such that ($F_t(\lambda) = F_{\rm true}(\lambda + \delta\lambda_t)$). These residual shifts introduce characteristic derivative-like signatures around absorption features in difference spectra. When the intrinsic variability amplitude is very small, as in LSR~J1835+3259, wavelength-jitter artifacts can dominate the leading principal components identified by a PCA decomposition. Correcting for these residual wavelength shifts is therefore essential for isolating genuine atmospheric variability.

\begin{figure}
	\includegraphics[width=1.\columnwidth]{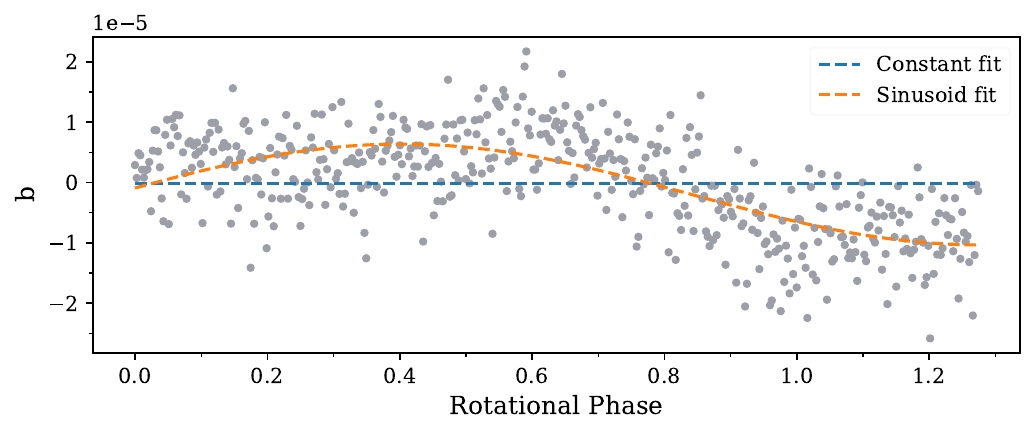}
    \caption{Wavelength shift coefficient as a function of rotational phase. The overall shifts are at the $\sim 10^{-5}$ level in fractional wavelength. The inferred $b(t)$ is fitted with both a constant model and a sinusoidal model, with the latter strongly preferred ($\Delta {\rm BIC} = 247$). The best-fit period of sinusoidal model is 4.98 h, which largely differ from the rotational period of 2.84 h of LSR~J1835+3259. }
    \label{fig:lsr_bdis}
    
\end{figure}

For small wavelength offsets $\delta\lambda_t$, we approximate the shifted spectrum using a first-order Taylor expansion:
\begin{equation}
F_{\rm true}(\lambda + \delta\lambda_t)
\approx
F_{\rm true}(\lambda)
+
\delta\lambda_t
\frac{dF_{\rm true}}{d\lambda}.
\end{equation}

In addition, small multiplicative variations may arise due to throughput changes or slit losses:
\begin{equation}
F_t(\lambda) = (1 + a(t))\, F_{\rm true}(\lambda + \delta\lambda_t).
\end{equation}

Substituting the Taylor expansion and neglecting second-order terms yields:
\begin{equation}
F_t(\lambda) \approx F_{\rm true}(\lambda)
+ a(t)\,F_{\rm true}(\lambda) + \delta\lambda_t \frac{dF_{\rm true}}{d\lambda}.
\end{equation}

Since the true spectrum is unknown, we approximate it using the mean spectrum $F_0(\lambda) \approx F_{\rm true}(\lambda)$, giving:
\begin{equation}
F_t(\lambda) \approx F_0(\lambda) +
a(t)\,F_0(\lambda) + b(t)\, \frac{dF_0}{d\lambda},
\end{equation}
where $a(t)$ represents a broadband scaling term and $b(t) = \delta\lambda_t$ represents the wavelength shift coefficient. The derivative term captures the characteristic wiggles induced by small wavelength shifts.

\begin{figure}
	\includegraphics[width=1.0\columnwidth]{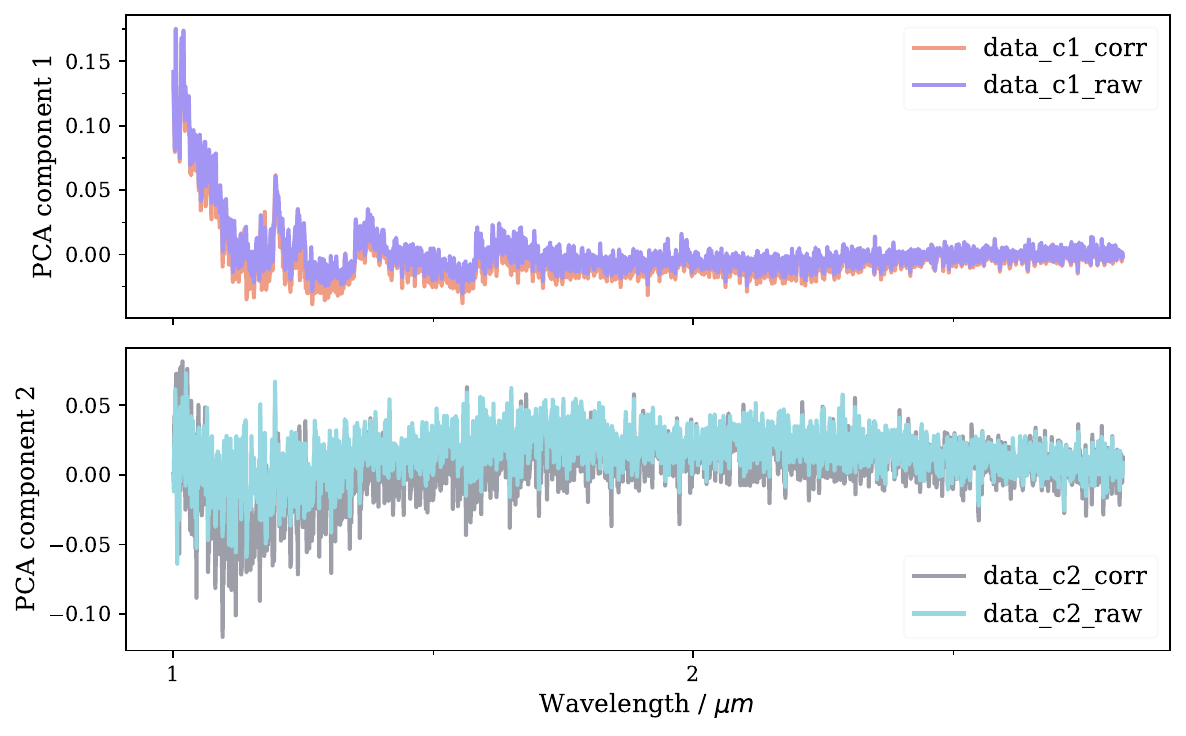}
   \caption{Comparison of the first two eigen-spectra before and after wavelength alignment. Both components can capture intrinsic atmospheric variability while also being affected by residual wavelength shifts. The first principal component remains largely unchanged after alignment, whereas the second shows more noticeable differences, indicating greater sensitivity to sub-pixel wavelength shifts.}
    \label{fig:data_eigenspectra}
    
\end{figure}

Figure \ref{fig:lsr_bdis} shows the inferred wavelength-shift coefficient, $b(t)$, as a function of rotational phase. The amplitude of the shift is small, at the level of $\sim10^{-5}$ in fractional wavelength. Nevertheless, $b(t)$ appears to exhibit a smooth, approximately sinusoidal variation over the observed 1.2 rotational cycles. To investigate whether the wavelength-shift coefficient traces rotational variability or instead arises from instrumental wavelength drift, we fit the inferred $b(t)$ using both a constant model and a sinusoidal model. The sinusoidal model is strongly preferred over the constant model, with $\Delta {\rm BIC}=247$. Allowing the period to vary freely yields a best-fit period of 4.98 h, substantially longer than the known rotational period of 2.84 h for  LSR~J1835+3259. As an independent check, we computed a Lomb--Scargle periodogram of $b(t)$ (Figure~\ref{fig:lombscargle}). The strongest periodogram peak occurs at 4.75 h, which is consistent with the best-fit sinusoidal model. However, the total observing baseline is only 3.6 h, shorter than the inferred $\sim$5 h period. Consequently, neither the sinusoidal fit nor the Lomb--Scargle periodogram provides a robust constraint on the true period. The apparent preference for a $\sim$5 h modulation likely reflects the limited temporal baseline and the degeneracy between long-period variability and slowly varying trends.

Overall, the wavelength-shift coefficient $b(t)$ exhibits significant low-frequency variability but shows no evidence of modulation at the known 2.84 h rotation period of LSR~J1835+3259. Instead, both the sinusoidal fit and the Lomb--Scargle analysis favor a characteristic timescale of approximately 5 h, which is inconsistent with the object's rotation. Although the limited 3.6 h observing baseline prevents a robust determination of the underlying period, the data indicate that the dominant variation in $b(t)$ is unlikely to originate from rotationally modulated atmospheric features. A fractional wavelength shift of $\sim10^{-5}$ corresponds to an effective radial-velocity variation of approximately 3 km s$^{-1}$ for LSR~J1835+3259, assuming $v\sin i = 50 \pm 5$ km s$^{-1}$ \citep{berger2008simultaneous}. Such shifts can, in principle, be produced by surface inhomogeneities, as spots distort rotationally broadened line profiles by suppressing flux from localized regions of the stellar surface \citep{aigrain2012simple,vanderburg2016radial}. However, spot-induced radial-velocity variations are expected to be phase-locked to the rotation period, and generating amplitudes of order 3 km s$^{-1}$ would require relatively large spot covering fractions ($\gtrsim0.06$) and/or strong brightness contrasts. In contrast, the observed long-timescale trend exhibits no detectable signature of the known rotational period and instrumental trace drift can produce sub-pixel wavelength shifts at the $\sim10^{-5}$ level on timescales of several hours and therefore provides a plausible explanation for the observed behavior.

\renewcommand{\arraystretch}{1.35}
\begin{table*}
\begin{threeparttable}
\centering
\caption{Baseline model parameters, their physical descriptions, and the corresponding maximum likelihood estimate (MLE) values.}
\begin{tabular}{lllr}
\hline
\hline
\textbf{Category} & \textbf{Parameter} & \textbf{Description} & \textbf{MLE Value\tnote{a}} \\
\hline

\multirow{13}{*}{Gas}
 & $\rm H_{2}O$ & Log$_{10}$ volume mixing ratio & $-3.66$ \\
 & $\rm CO$ & Log$_{10}$ volume mixing ratio & $-3.65$ \\
 & $\rm TiO$ & Log$_{10}$ volume mixing ratio & $-9.07$ \\
 & $\rm VO$ & Log$_{10}$ volume mixing ratio & $-8.73$ \\
 & $\rm CrH$ & Log$_{10}$ volume mixing ratio & $-8.40$ \\
 & $\rm Na$ & Log$_{10}$ volume mixing ratio & $-7.05$ \\
 & $\rm K$ & Log$_{10}$ volume mixing ratio & $-8.26$ \\

 & $\mathbf{Fe}$\tnote{b} & $\log_{10}$ volume mixing ratio & $-5.53$ \\
 & $\mathbf{Ca}$\tnote{b} & Log$_{10}$ volume mixing ratio & $-6.68$ \\
 & $\mathbf{Al}$\tnote{b} & Log$_{10}$ volume mixing ratio & $-6.41$ \\
  
 & $\rm FeH$ & Log$_{10}$ deep volume mixing ratio at reference pressure & $-6.14$ \\
 & $\bm{P_{\rm ref}^{\rm FeH}}$\tnote{b} & FeH rainout pressure & $1.20$ \\
 & $\bm{\alpha_{\rm FeH}}$\tnote{b}  & FeH vertical abundance gradient & $0.43$ \\
 & $\bm{\log P_{\rm ref}^{\rm H^{-}}}$ &  Mid point pressure level where  perturbation happens & $-2.21$ \\
 & $\Delta P_{\rm H^{-}}$ & Pressure extent of H$^{-}$ perturbation & $0.84$ \\
 & $\rm H^{-}_{pert}$ & Amplitude of H$^{-}$ abundance perturbation & $1.09$ \\

\hline

\multirow{6}{*}{Cloud}
 & $\rm f_{\rm cld}$ & Cloud fractional coverage & $0.46$ \\
 & $\tau_{\rm pcs}$ & Cloud optical depth at 1 $\mu$m & $78.67$ \\
 & $\log P_{\rm pcs}$ & Cloud top pressure & $0.84$ \\
 & $\Delta P_{\rm pcs}$ & Cloud thickness & $1.29$ \\
 & $\bm{\omega_{\rm pcs}}$\tnote{b} & Single-scattering albedo & $0.005$ \\
 & $\bm{\alpha_{\rm pcs}}$\tnote{b} & Cloud opacity wavelength index ($\tau_{\rm cld}\propto\lambda^\alpha$) & $-5.96$ \\

\hline

\multirow{6}{*}{Refinement Parameters\tnote{d}}
 & $\bm{\log g}$\tnote{b} & Surface gravity (cm s$^{-2}$) & $5.37$ \\
 & $\boldsymbol{\mathit{R^{2}/D^{2}}}$\tnote{b} & Radius-to-distance scaling factor & $1.54\times10^{-19}$ \\
 & $\Delta\lambda$ & Wavelength offset & $0.00$ \\
 & $\bm{\log f}$\tnote{b} & Tolerance factor & $-28.50$ \\
 & $\bm{\gamma}$\tnote{b} & Temperature smoothing hyperparameter & $3656.18$ \\
 & $\boldsymbol{\mathit{\rm [M/H]}}$\tnote{b} & Atmospheric metallicity & $-0.97$ \\

\hline

\multirow{1}{*}{Temperature Structure}
 & $T_i$\tnote{c} & Temperature at 13 pressure knots & $***$ \\

\hline
\end{tabular}

\begin{tablenotes}
\item[a] MLE denotes the maximum likelihood estimate.

\item[b] Bold parameters are held fixed during the subsequent time-resolved retrievals. These include the surface gravity, radius-to-distance scaling factor, tolerance factor, metallicity, and cloud particle scattering properties. Each time-variable parameter is assigned an independent sinusoidal phase shift, allowing for asynchronous variability among different atmospheric processes. These phase-shift parameters are not listed in this table.

\item[c] The temperature profile is parameterized using 13 pressure knots.

\item[d] $\log f$ accounts for scatter not captured by the
reported observational uncertainties. 
$\gamma$ controls the prior penalty on curvature in the
PT profile, regulating the degree of smoothing
between adjacent temperature layers.
\end{tablenotes}

\label{tab1}
\end{threeparttable}
\end{table*}

Given the small amplitude of the inferred wavelength shifts ($\sim10^{-5}$), the wavelength-aligned dynamic spectra are visually indistinguishable from the original data (Figure~\ref{fig:raw_corr_spectra}). However, as shown in  Figure~\ref{fig:data_eigenspectra}, the correction has a discernible effect on the eigen-spectra obtained through principal component analysis (PCA). Both of the first two principal components can contain intrinsic atmospheric variability, and residual wavelength shifts can contribute to either component. The overall structure of the first component is largely preserved after alignment, suggesting that wavelength shifts have only a modest influence on the dominant mode of variability. The second component changes more noticeably, indicating greater sensitivity to sub-pixel wavelength shifts. This sensitivity does not establish a purely instrumental origin for the second component, as wavelength-shift signatures can be more easily distort the weaker atmospheric variability it captures.

Figure~\ref{fig:variance} compares the explained variance fractions before and after wavelength alignment. The first two components account for a slightly smaller fraction of the total variance in the corrected dataset, consistent with the removal of a wavelength-shift contribution to these modes. Because these fractions are normalized by the total variance of each dataset, this change alone does not establish that all instrumental contamination has been removed. Nevertheless, the correction reduces the contribution associated with the fitted wavelength shifts and allows a cleaner assessment of intrinsic spectral variability. We therefore retain both corrected components in the subsequent time-resolved retrievals, using the wavelength-aligned spectra and their corresponding eigen-spectra.

\section{Time-resolved retrieval framework}\label{sec:tempawral}

To investigate the physical mechanisms underlying the observed variability, we perform atmospheric time-resolved retrievals on the full JWST/NIRISS-SOSS time-series spectra of LSR~J1835+3259 using the \texttt{Tempawral}\footnote{\url{https://github.com/fwang23nh/Tempawral}} framework. A detailed description is provided in \citet{wang2026tempawral}, here we summarize its key features.

The underlying assumption of \texttt{Tempawral} is that the observed rotational variability arises from multiple heterogeneous atmospheric regions with distinct chemical compositions, cloud properties, and/or thermal structures superimposed on an otherwise more homogeneous background. As these regions rotate into and out of view, they produce time-dependent changes in the disk-integrated spectrum, which can be represented as temporal variations in disk-averaged atmospheric properties, such as gas abundances or longitudinally averaged temperature profiles. To model these temporal variations, \texttt{Tempawral} comprises three modules: (1) a time-series forward model that generates spectra at discrete rotational phases, (2) a principal component analysis module that reduces the dimensionality of the spectral time series and extracts the dominant modes of variability, and (3) a Bayesian retrieval framework that infers the time-evolution of atmospheric parameters directly from these variability modes.

The retrieval procedure proceeds iteratively. First, a conventional atmospheric retrieval is performed on the time-averaged spectrum to determine the baseline atmospheric state, with the maximum-likelihood solution serving as the reference model. Time-dependent perturbations are then introduced to selected atmospheric parameters to generate a forward model of the spectral time series. PCA is applied to both the model and observed spectra to derive their respective eigen-spectra, and the perturbation parameters are inferred by comparing the model and observed variability in PCA space. This process is repeated until convergence is achieved in the space of the principal components.

\subsection{Reference values from the baseline retrieval}
\label{sec:maths}

In Paper I \citep{Wang2026b}, we performed retrievals on the extreme variability states of LSR~J1835+3259 and found potential atmospheric heating. Here, we follow a similar approach and retrieve the atmospheric properties from the time-averaged spectrum constructed from all 475 exposures. We adopt the resulting atmospheric state as the baseline for modeling variability arising from surface inhomogeneities modulated by rotation. This choice is consistent with our PCA analysis, which subtracts spectral variability through deviations from the mean spectrum.

Although the JWST/NIRISS-SOSS observations extend down to 0.85~$\mu$m, the current models do not adequately reproduce the pressure-broadened wings of the K and Na resonance lines at shorter wavelengths. We therefore exclude the 0.85--1.0~$\mu$m region to avoid introducing systematic biases into the retrieved atmospheric properties. The temperature profile is parameterized following \citet{line2015uniform} using a smoothed 13-knot spline. Thirteen temperature nodes ($T_i$) are evenly spaced in log-pressure from $10^{-4}$ to $10^{2.4}$ bar. We adopt non-uniform vertical parameterizations for FeH to capture rainout effects and for H$^{-}$ to account for possible aurora-induced chemistry. A patchy cloud model is included to represent atmospheric heterogeneity. The best-fit parameters are summarized in Table~\ref{tab1}. The spectrum is primarily shaped by absorption from H$_2$O, CO, CO$_2$, CH$_4$, NH$_3$, CrH, FeH, Na, K, Fe, Ca, and Al. The retrieved pressure--temperature profile is warmer in the upper atmosphere than the reference grid-model profiles and approaches an adiabat at pressures above $\sim$10~bar.

We note that the baseline atmosphere retrieved from the time-averaged spectrum has an upper atmosphere approximately 300~K warmer and a greater cloud optical depth than the best-fitting models presented in Paper~I. We also performed time-series retrievals using a baseline with this cooler upper atmosphere, but these did not converge to a satisfactory fit to the full time-series dataset. This suggests that the choice of baseline atmosphere materially affects the subsequent eigen-spectra retrieval and that, within our adopted variability parameterisation, the time-series data are more readily reproduced using a warmer upper atmosphere. However, failure to converge does not by itself exclude the cooler baseline. Alongside model comparison using the Bayesian Information Criterion (BIC) or Bayesian evidence, time-series observations provide an additional test of whether a baseline atmosphere can reproduce the observed variability. The information contained in these data can therefore help identify limitations in models inferred from the time-averaged spectrum and guide further refinement of the baseline retrieval.

\subsection{Time-variable perturbations and simulated time-series spectra}

The baseline retrieval provides a first-order description of a homogeneous atmosphere. To model the observed variability, \texttt{Tempawral} introduces time-dependent perturbations that represent heterogeneous surface features rotating into and out of view. We consider three classes of time-variable parameters: chemical abundances, cloud properties, and temperature structure. The parameters allowed to vary in this work are listed in Table~\ref{tab1}.  Each parameter is assumed to vary sinusoidally about its reference value, reflecting periodic modulation caused by rotating surface features. To allow for asynchronous variability among different atmospheric processes, each time-variable parameter is assigned a free retrieved phase shift.

\begin{figure*}
	\includegraphics[width=2.15\columnwidth]{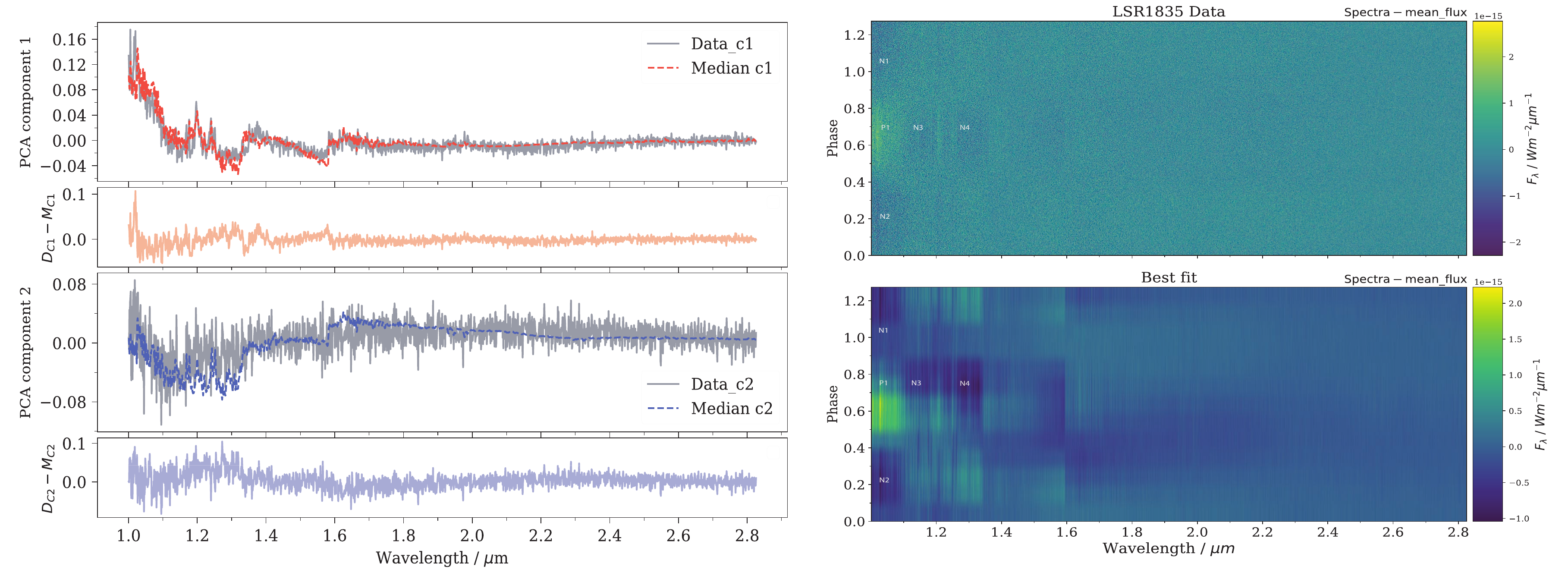}
    \caption{\textbf{Left:} Observed and best-fit model eigen-spectra. The residuals defined as the difference between the retrieved median eigen spectrum and the data eigen spectrum are also shown.
    \textbf{Right:} Upper panel shows the JWST/NIRISS-SOSS time-series spectra of LSR~J1835+3259 (475 spectra), with variability visualized as deviations from the mean spectrum at each phase. The lower panel shows the corresponding best-fit reconstruction from \texttt{Tempawral}. Prominent positive (P1) and negative (N1--N4) variability features are indicated in both the data and the model.}
    \label{fig:data_tspec_fit}
\end{figure*}

In the baseline retrieval, the H$^{-}$ and FeH abundance profiles are parameterized as vertically non-uniform, each with three free parameters (Table~\ref{tab1}). For the time-resolved retrievals, these vertical abundance profiles are initialized from the baseline solution. The FeH rainout pressure ($P_{\rm ref}^{\rm FeH}$) and vertical gradient ($\alpha_{\rm FeH}$) are held fixed at their baseline values, while the FeH abundance is allowed to vary at the reference pressure. Similarly, for H$^{-}$, the baseline profile is adopted as the initial state, and we retrieve perturbations to the H$^{-}$ abundance at the reference pressure. In addition, the pressure extent of the H$^{-}$ perturbation ($\Delta P_{\rm H^{-}}$) is treated as a time-variable parameter, allowing both the perturbation amplitude ($\rm H^{-}_{pert}$) and its vertical extent to evolve with rotational phase. Each time-variable parameter evolves around its reference value via an independent sinusoidal perturbation, characterized by an amplitude and a phase shift, following \citet{wang2026tempawral}. For the temperature structure, perturbations are applied directly to the baseline pressure--temperature profile rather than to the spline parameters. This approach captures localized thermal features such as hot or cold regions, which may arise from processes including auroral heating, thermochemical instabilities, or radiative cooling. The perturbation is parameterized by a central pressure $\log p_{\rm ref}$, a vertical extent $\log dp$, and a temperature amplitude $T_{\rm pert}$. At each time step, the full set of atmospheric parameters defines a snapshot atmosphere. These snapshots form a time-dependent parameter matrix, which is passed to the forward model to generate synthetic time-series spectra.

\begin{figure*}
	\includegraphics[width=2\columnwidth]{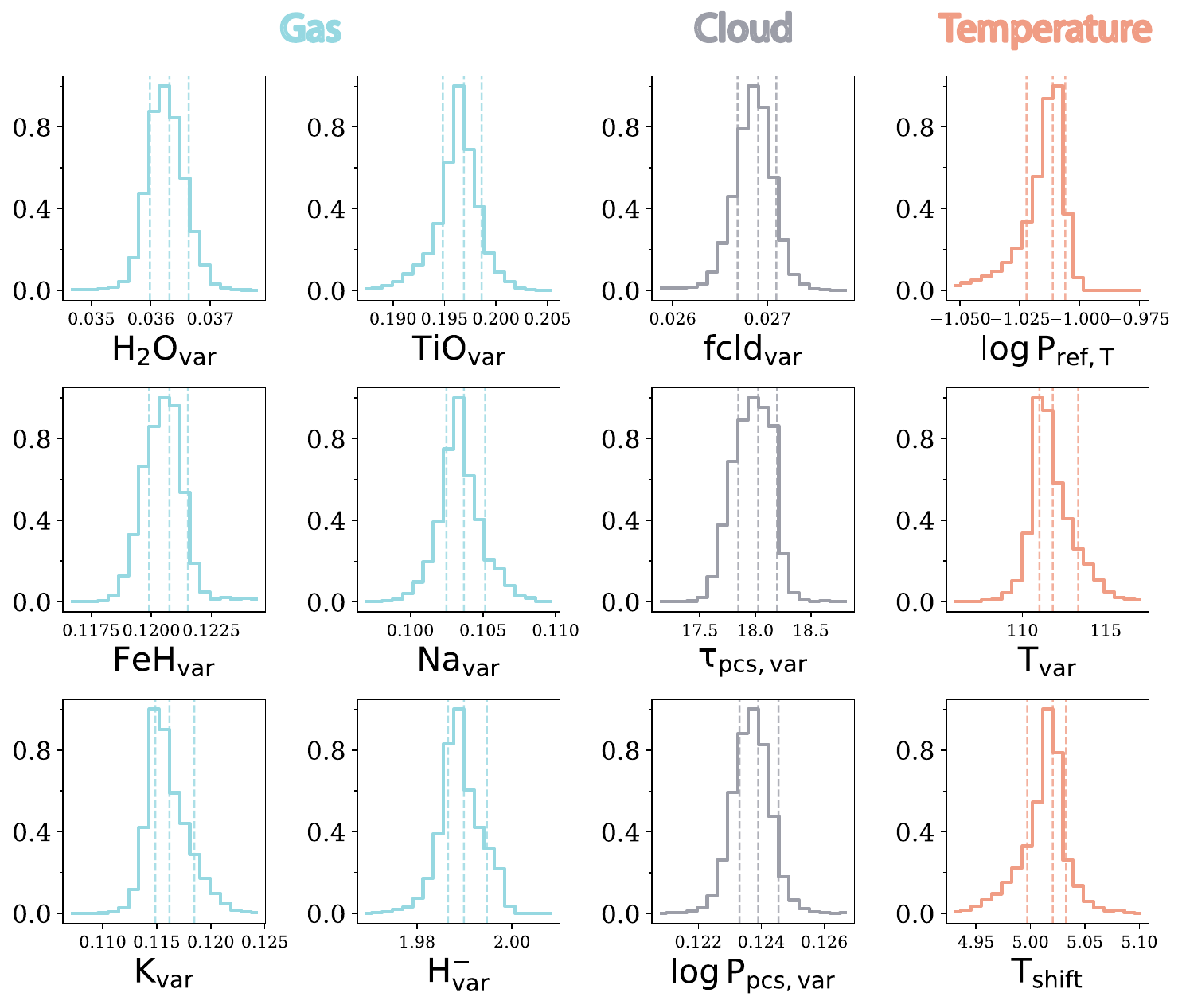}
    \caption{Marginalized posterior probability distributions for the time-variable parameters inferred from the JWST/NIRISS-SOSS observations of LSR~J1835+3259. Dashed lines indicate the 16th, 50th, and 84th percentiles of each distribution. The parameters are grouped into three categories: gas abundances, cloud properties, and temperature structure. The variations of gases are in dex units. The parameter $\rm T_{shift}$ specifies the phase shift of the sinusoidal temperature variation over the rotational cycle and ranges from $0$ to $2\pi$.}
    \label{fig:corner_data}
\end{figure*}

\subsection{Extracting dominant variability patterns with PCA}

Principal component analysis is applied to both the observed and simulated time-series spectra to extract orthogonal modes of spectral variability, referred to as eigen-spectra. These components provide a compact representation of the dominant variability patterns and enable efficient comparison between models and data. In this work, we retain the first two principal components ($N_{\rm PC} = 2$). We note that the first two components only capture total explained variance of approximately 5\%. However, any additional components beyond the first two provide an explained variance of $\lesssim 0.5\%$ each (see Figure \ref{fig:variance}). The relatively small
explained-variance fraction reflects the intrinsically weak variability of LSR J1835 compared to the measurement noise,  since the variance
associated with the astrophysical signal scales with the square of its
variability amplitude. The two components reproduce the majority of the spectral variability in LSR~J1835+3259, with the majority of the variance in the data being explained by white noise \citep{pike2026jwst}.

\subsection{Statistical inference on eigen-spectra}

\texttt{Tempawral} aims to recover the perturbation amplitudes and phase shifts of selected time-variables from baseline retrieval that best reproduce the observed variability. This is achieved by comparing the modeled and observed eigen-spectra. To propagate the observational uncertainties from the time-series spectra into the PCA-derived eigen-spectra, we perform a Monte Carlo simulation. Specifically, we generate 10,000 noisy realizations of the time-series spectra by perturbing each flux measurement with a random value drawn from a uniform distribution over the interval $[-1\sigma,,1\sigma]$. Principal component analysis is then applied independently to each realization to obtain the corresponding eigen-spectra. The median of the resulting eigen-spectrum distribution is adopted as the best estimate, while the 16th and 84th percentiles define the propagated $1\sigma$ uncertainty associated with the observational noise.

In addition to the eigen-spectra, we include the wavelength-dependent peak-to-peak variability amplitude measured in the original flux domain in the likelihood function \citep{wang2026tempawral}. This additional constraint ensures that the retrieved model reproduces both the principal components of the variability and its absolute amplitude in the observed spectra. Posterior distributions of the time-dependent parameters are then sampled using the nested sampling algorithm implemented in \texttt{PyMultiNest} \citep{feroz2009multinest,buchner2014x}.

\begin{figure*}
	\includegraphics[width=2.1\columnwidth]{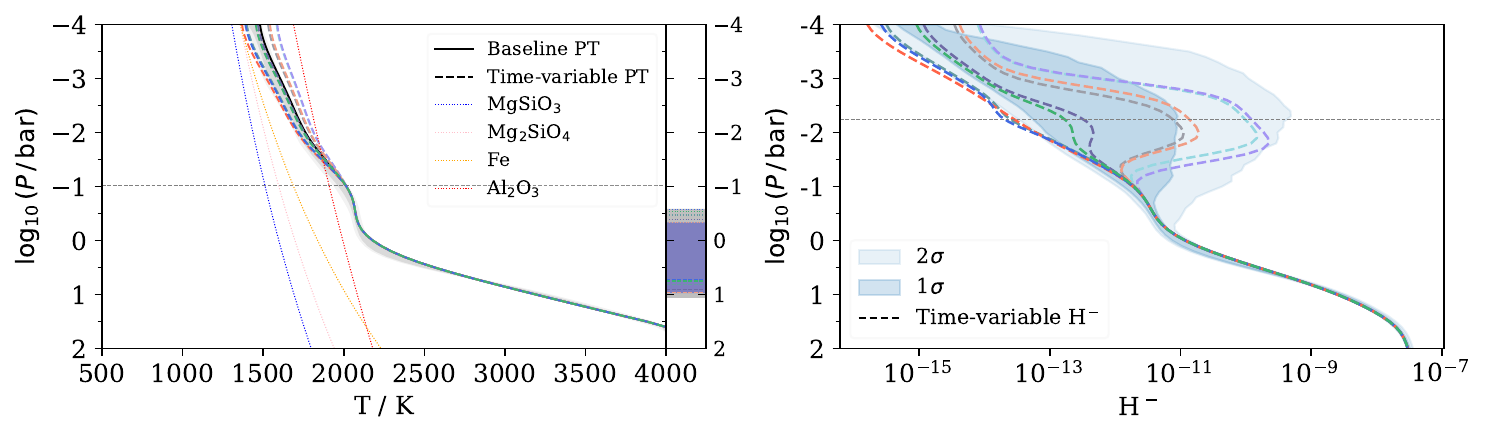} 
    \caption{\textbf{Left:} Evolution of the temperature structure and cloud distribution in LSR~J1835+3259. Colored lines show the temperature profiles and cloud deck distributions at 10 evenly spaced time steps. The black solid line indicates the median pressure--temperature profile from the time-averaged spectrum retrieval, with gray shaded regions representing the $1\sigma$ and $2\sigma$ confidence intervals. Phase-equilibrium condensation curves for representative cloud species are shown as colored dotted lines. Cloud pressures (in bar) are indicated on the right axis, and time-dependent cloud deck locations are marked by horizontal dotted lines. The retrieved temperature perturbation is approximately 110~K in the upper atmosphere, extending down to pressures of $\sim 10^{-1}$~bar (dashed horizontal line)
    \textbf{Right:} Evolution of the H$^{-}$ abundance in LSR~J1835+3259. Colored lines show the H$^{-}$ mixing ratio profiles at 10 evenly spaced time steps. Shaded regions indicate the $1\sigma$ intervals derived from 
    from the baseline retrieval. The  H$^{-}$ abundance perturbation is centered near $10^{-2.2}$~bar, as represented by the dashed horizontal line}
    \label{fig:data_pt_hmins_evole}
\end{figure*}

\section{Results}\label{sec:result}
\subsection{Eigen-spectra and spectro-temporal variability}

The left panel of Figure~\ref{fig:data_tspec_fit} compares the observed eigen-spectra with those of the best-fitting model. The model reproduces the overall shapes of both principal components, although discrepancies remain. In particular, between 1.6 and 2.0~$\mu$m, the model overpredicts the magnitude of the normalised second component. This interval lies near the transition between $\mathrm{H}^{-}$ bound-free and free-free opacity, suggesting that the adopted single sinusoidal perturbation may not fully capture the effects of spatial or temporal variations in $\mathrm{H}^{-}$ opacity. Such complexity could arise from spatially inhomogeneous energy deposition, although this interpretation is not unique.
Prominent discrepancies also occur near 1.3~$\mu$m in both components, with no clear attribution to variations in any single model parameter. These mismatches may reflect contributions from multiple surface regions or vertically extended atmospheric structures that are not adequately represented by the a single sinusoidal perturbation. Low-level, coherent residual structures are also present in both components. Although wavelength jitter in time-series data can produce similar features, the prior wavelength alignment suggests that these residuals are unlikely to be instrumental in origin. Instead, they point to higher-order variability modes that are not captured by the current model parameterization.

The right panel of Figure~\ref{fig:data_tspec_fit} compares the observed and reconstructed spectro-temporal variability, visualized as deviations from the mean spectrum. For clarity, we highlight the prominent positive (P1) and negative (N1--N4) variability patterns in both the observed and reconstructed time-series data. The model reproduces the dominant variability features, particularly the strong P1 signal and the negative structures in the 1.0--1.4\,$\mu$m range. The variability contrast appears stronger in the reconstructed model, as the PCA representation isolates the dominant variability modes while suppressing observational noise present in the original time-series data. The prominent features around $\sim$1\,$\mu$m, including P1, N1, and N2, are likely driven by variations in FeH opacity.

To illustrate qualitatively how variations in different atmospheric properties shape the eigen-spectra, we cumulatively introduce the best-fitting variations in each model parameter and compare the resulting model eigen-spectra with those derived from the observations (Figure~\ref{fig:cumulative_variations}).
Variations in $\mathrm{H}^{-}$ abundance and temperature establish the broad shape of the eigen-spectra, as shown in the top panels, with both affecting the continuum. Temperature variations also introduce additional structures in PC1. Including cloud variations suppresses these broad oscillations and improves agreement with the observed eigen-spectra beyond 1.6~$\mu$m. Adding TiO and FeH variations further improves the agreement at shorter wavelengths, particularly across their absorption bands between 1 and 1.6~$\mu$m. Finally, variations in Na, K, and H$_2$O refine the remaining spectral features, bringing the model eigen-spectra into closer agreement with the observations.

We quantify the contributions of individual atmospheric parameters to the observed variability in the following subsection.

\begin{figure*}
	\includegraphics[width=2.1\columnwidth]{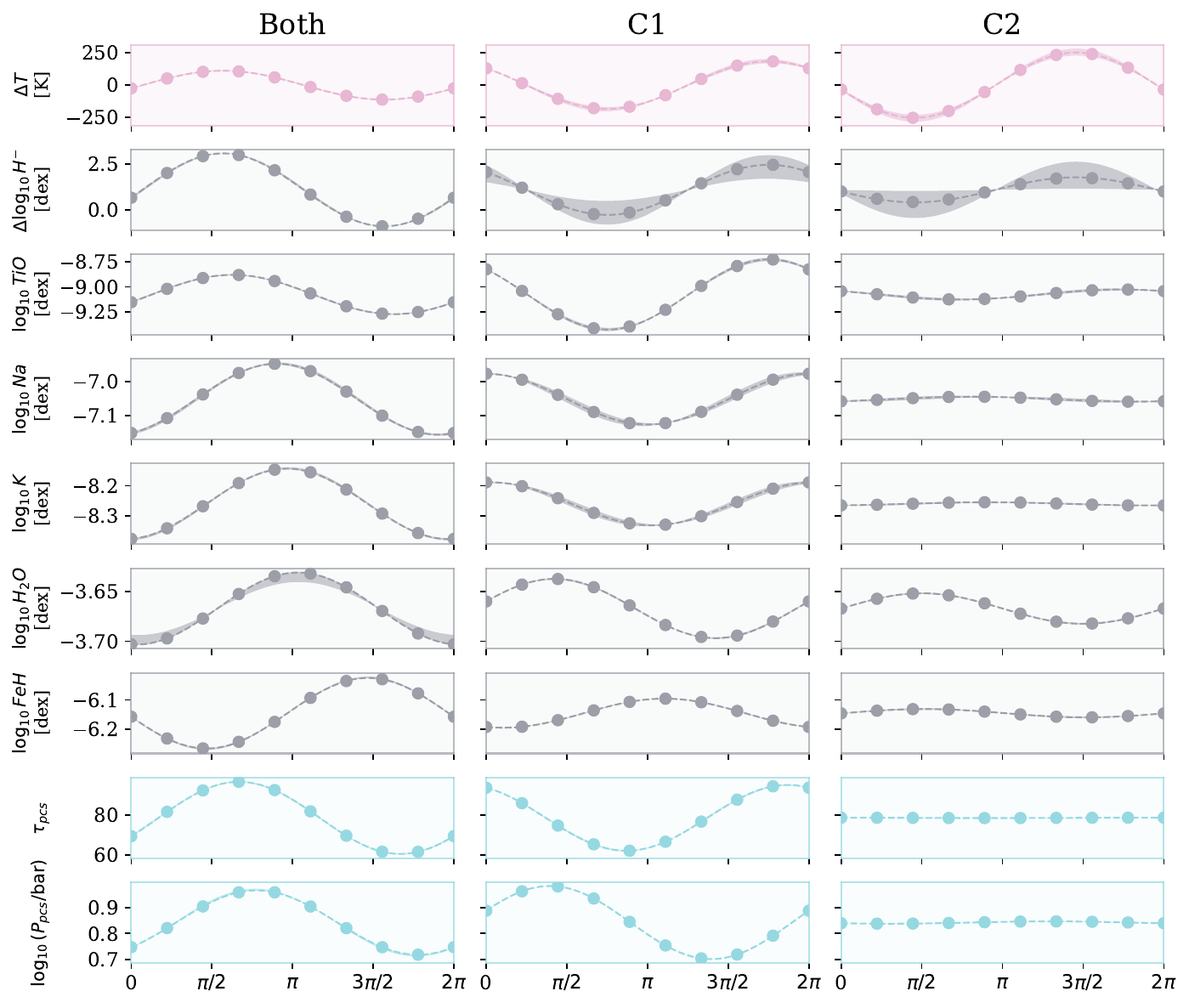} 
    \caption{Time-evolving distributions of atmospheric parameters for three retrieval configurations: fitting both principal components simultaneously (\texttt{Both}), fitting only the first component (\texttt{C1}), and fitting only the second component (\texttt{C2}). Although the inferred parameter values differ between configurations, the patterns of co-variation among atmospheric properties (e.g., between $\mathrm{H}^{-}$ and $\Delta T$, and among TiO, FeH, and $\tau_{\rm pcs}$) remain broadly consistent.}
    \label{fig:data_phase_params}
\end{figure*}

\subsection{Variability drivers of LSR~J1835+3259}

The best-fit variability model for LSR~J1835+3259 includes a temperature perturbation of $\sim$110 K centered near 0.1 bar, together with variations in the abundances of H$^{-}$, TiO, FeH, H$_2$O, and alkali species, as well as changes in cloud properties including coverage, optical depth, and vertical distribution. In the baseline retrieval, the H$^{-}$ and FeH abundance profiles are parameterized as vertically non-uniform, each with three free parameters (Table~\ref{tab1}). For the time-resolved retrievals, the vertical abundance profiles are initialized from the baseline solution, while perturbations to the H$^{-}$ and FeH abundances are retrieved at their respective reference pressures. Figure~\ref{fig:corner_data} shows the marginalized posterior distributions of the variability amplitudes and phase shifts for key atmospheric parameters (see Figure~\ref{fig:corner} for the full set of parameters). 

Among the chemical species, H$^{-}$ exhibits the largest variability, with $\log {\rm H}^{-}_{\rm var} = 1.98^{+0.005}_{-0.003}$. Followed by TiO and FeH, with $\log {\rm TiO}_{\rm var} = 0.19^{+0.002}_{-0.002}$ and $\log {\rm FeH}_{\rm var} = 0.12^{+0.001}_{-0.001}$. Alkali species (Na and K) show moderate variability at the $\sim$0.1 dex level, while H$_2$O exhibits only tiny variance, with $\log {\rm H_2O}_{\rm var} = 0.036^{+0.0003}_{-0.0003}$. This pattern is broadly consistent with the extreme-state analysis presented in Paper I \citep{Wang2026b}, where H$^{-}$ and FeH were identified as key drivers of spectral variability. The strong variability in H$^{-}$, combined with relatively weak variations in H$_2$O, indicates that continuum opacity changes play a dominant role in shaping the observed variability. The significant variability in TiO is also notable and may reflect sensitivity to both temperature and cloud structure, which we explore further in Section~\ref{sec:dis}. The retrieved reference pressure for the temperature perturbation is $\log P_{\rm ref} = -1.01^{+0.005}_{-0.01}$~bar, corresponding to approximately 0.1 bar. The perturbation is parameterized to extend upward from this pressure level. In comparison, the H$^{-}$ perturbation is centered at $\log P{\rm ref}^{\rm H^{-}} = -2.21$~bar with a variance on vertical extent of $\Delta P_{\rm H^{-},var} = 0.75^{+0.01}_{-0.23}$~dex (baseline $\Delta P_{\rm H^{-}} = 0.84$ ). The reference pressure of the temperature perturbation lies within the vertical extent of the retrieved H$^{-}$ perturbation region, suggesting a physical connection between the temperature enhancement and the increased H$^{-}$ opacity. Such behavior is consistent with a auroral scenario in which localized energy deposition heats the upper atmosphere and enhances H$^{-}$ opacity.

To visualize the coupled evolution of temperature and H$^{-}$, Figure~\ref{fig:data_pt_hmins_evole} shows the evolution of the temperature structure, cloud vertical location, and H$^{-}$ mixing ratios across 10 time steps. A strong temperature perturbation is recovered, with an amplitude of $T_{\rm var} = 111.82^{+1.53}_{-0.80}$ K. The perturbed profiles show clear heating at pressures lower than $\sim$ 0.1 bar relative to the baseline profile. The H$^{-}$ abundance varies in phase with temperature, with higher temperatures corresponding to enhanced H$^{-}$ opacity. This correlation arises from both direct perturbations to the H$^{-}$ profile and the intrinsic temperature dependence of its chemical equilibrium abundance, as higher temperatures increase the free electron population and thus promote H$^{-}$ formation. Cloud properties also exhibit significant variability. The cloud base pressure varies with $\log P_{\rm pcs,var} = 0.12^{+0.0006}_{-0.0006}$ and together with a $\sim$ 2\% variation in cloud fraction, while the optical depth shows substantial variability with $\tau_{\rm pcs,var} = 18.02^{+0.16}_{-0.18}$. Variations in cloud vertical structure shift the pressure location of photosphere, which may modulate the contribution of species affected by condensation and rainout, such as FeH and TiO. In contrast to H$^{-}$, the retrieved perturbations in the TiO and FeH abundances are relatively modest, with amplitudes of approximately 0.2 dex. We attribute these apparent abundance variations primarily to changes in the vertical cloud structure, which alter the photospheric depth and therefore sample different layers of the atmosphere where the abundances of TiO and FeH vary because of condensation and rainout. This interpretation is further supported by the fact that the retrieved phases of the TiO and FeH variability closely track those of the cloud parameters. Consequently, the retrieved perturbations should not be interpreted as direct evidence for intrinsic abundance changes at a fixed pressure level, as they are likely coupled to cloud-induced changes in the atmospheric layers being probed.

The presence of a deep opacity source is consistent with the conclusions of Paper~I, in which cloudy models were strongly preferred over cloud-free models for reproducing the observed spectrum. This result is also broadly consistent with the recent analysis of \citep{iyer2026sphinx}, who found that condensate opacity remains important even for relatively hot late-M dwarfs with effective temperatures below $\sim$2900~K, including objects comparable to LSR~J1835+3259. In the time-resolved retrievals, however, the inferred properties of this deep opacity source vary with rotational phase. Although this variability is represented through changes in the cloud parameters, it does not necessarily imply that the physical cloud structure itself is changing by the full retrieved amount. The retrieved cloud properties place the opacity source near $\sim$2~bar and $\sim$2200~K, where it is difficult to identify a plausible condensate species using current equilibrium cloud grids. This may indicate limitations in the one-dimensional retrieval framework, which represents all surface inhomogeneities solely through variations in temperature, chemistry, and cloud properties. In particular, localized magnetically driven spots could reduce the local temperature and emergent flux as they rotate into and out of view, producing spectral changes that partially mimic variations in deep cloud opacity, cloud fraction, or optical depth. The retrieved cloud variability may therefore reflect a combination of genuine changes in condensate structure and the changing visibility of magnetically modified atmospheric regions. Disentangling these effects will require models that treat magnetic spots and cloud heterogeneity simultaneously, ideally within a multidimensional and time-dependent framework.

Overall, the coupled evolution of temperature, continuum opacity, and "cloud" structure highlights the complex interplay of physical processes governing the rotational spectral variability of LSR~J1835+3259.






\section{Discussion}\label{sec:dis}

The analysis presented above assumes a single sinusoidal parameterization for each time-variable parameter and fits the first two principal components simultaneously. This approach ensures that the recovered variability pattern is consistent with the dominant modes of variability in the data. However, a single atmospheric parameter may give rise to multiple asynchronous surface features. For example, two regions with enhanced and depleted H$_2$O abundance relative to the background may coexist and evolve differently with rotation. In such cases, a single amplitude and phase shift are insufficient to capture the full complexity of the global variability pattern.

To explore how such asynchronous structures influence the observed variability and eigen-spectra, we perform additional retrievals using three configurations: fitting both principal components simultaneously (\texttt{Both}), fitting only the first component (\texttt{C1}), and fitting only the second component (\texttt{C2}).

\subsection{Separating the contributions of variability drivers in each eigen-spectrum}

Figure~\ref{fig:data_phase_params} summarizes the retrieved time-variable parameters for the three model configurations. The inferred phase distributions differ substantially among the scenarios. This behavior is partly driven by degeneracies between the phase-shift parameters, as discussed in \citet{wang2026tempawral}. Furthermore, the PCA decomposition does not uniquely separate variability arising from individual atmospheric processes. A single physical mechanism can contribute to multiple eigen-spectra, making it challenging to associate a given principal component with a unique surface feature or atmospheric phenomenon.

Despite these limitations, the comparison provides valuable insight into the dominant physical processes contributing to each component. All three configurations recover strong temperature perturbations in the upper atmosphere, exceeding 100 K, together with significant variability in H$^{-}$ abundance. In every case, H$^{-}$ varies approximately in phase with temperature, such that higher temperatures correspond to enhanced H$^{-}$ opacity. The \texttt{C2} model retrieves a larger temperature perturbation amplitude of approximately 250 K, compared to the \texttt{C1} and \texttt{Both} models. This stronger temperature variability improves the fit to the second principal component, particularly across the $J$-band region.
Overall, both principal components are shaped primarily by variations in temperature and H$^{-}$ abundance. However, the first component (\texttt{C1}) also exhibits contributions from variability in TiO, FeH, H$_2$O, and alkali abundances, as well as changes in cloud optical depth and vertical structure. In contrast, as shown in the right panel of Figure~\ref{fig:data_phase_params}, the temporal evolution of cloud properties and molecular abundances in the \texttt{C2} model is comparatively quiescent relative to the \texttt{C1} and \texttt{Both} models. The second component (\texttt{C2}) is therefore dominated by variability in upper-atmospheric temperature and H$^{-}$ opacity, with only a minor contribution from deeper cloud structures.

\begin{figure}
	\includegraphics[width=1.0\columnwidth]{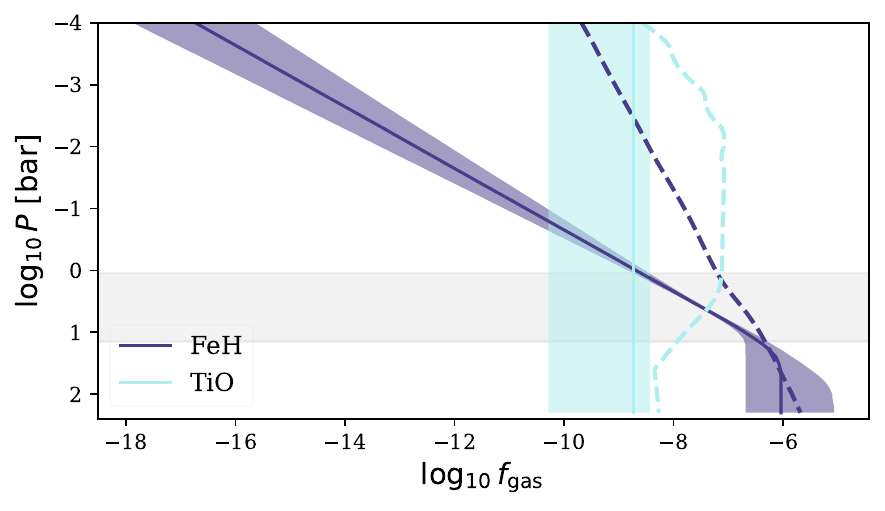}
    \caption{Retrieved FeH and TiO abundance profiles for LSR~J1835+3259, compared to thermochemical equilibrium predictions from baseline retrievals. The equilibrium profiles, calculated using the inferred [M/H] and C/O values, are shown as dashed lines. Shaded regions indicate the 16th to 84th percentile ranges of the retrieved abundances. The horizontal shaded band marks the approximate location of the photosphere.}
    \label{fig:fehtio_chemq}
\end{figure}

\begin{figure*}
	\includegraphics[width=2.1\columnwidth]{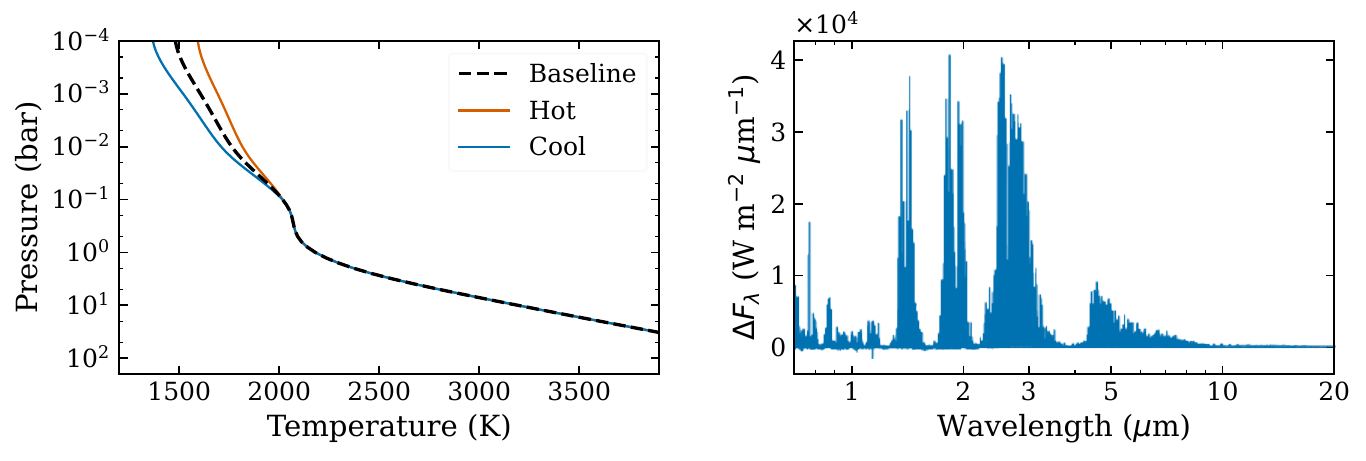}
    \caption{Extrema temperature profiles and their associated spectral contrast.
    Left: The baseline pressure--temperature profile (black dashed line) and
    the hot and cool profiles corresponding to the extrema of the temperature
    perturbation shown in the left panel of Figure~\ref{fig:data_pt_hmins_evole}.
    Right: The difference between the emergent surface flux spectra of the
    hot and cool profiles.}
    \label{fig:lsr_heating}
\end{figure*}

\subsection{Co-evolving atmospheric properties}

Although the three configurations yield different parameter solutions, the co-evolution patterns among atmospheric properties are broadly consistent. In the upper atmosphere, temperature and H$^{-}$ abundance vary in phase across all scenarios, indicating a tightly coupled process. This behavior is consistent with localized energy deposition that simultaneously heats the atmosphere and enhances H$^{-}$ opacity.

For the \texttt{Both} and \texttt{C1} models, the abundances of Na, K, and H$_2$O exhibit similar temporal evolution and are broadly correlated with temperature, albeit with slight phase offsets. More notably, TiO and FeH exhibit distinct relationships with the cloud properties. TiO varies in phase with the cloud optical depth, whereas FeH varies in anti-phase. To interpret these trends, we compare the retrieved photospheric pressure levels with the vertical abundance profiles predicted by chemical equilibrium. The dashed curves in Figure~\ref{fig:fehtio_chemq} show the equilibrium rainout chemistry from the Sonora grid models \citep{lodders2002atmospheric,visscher2006atmospheric,visscher2010deep,visscher2012chemical,marley2021sonora}. In the pressure range probed by the observations, TiO and FeH exhibit opposite vertical abundance gradients as a consequence of condensation and rainout. Variations in the cloud optical depth shift the effective photosphere to different pressure levels. Because the equilibrium abundances of TiO and FeH vary with pressure, the emergent spectrum samples different effective abundances as the photosphere moves through the atmosphere, even if the underlying chemical abundance profiles remain unchanged. As the cloud optical depth increases, the photosphere shifts to lower pressures, where the equilibrium TiO abundance is higher while the FeH abundance is lower. This naturally explains the observed in-phase correlation between TiO and cloud optical depth, and the anti-phase correlation for FeH. 

In our retrieval framework, however, TiO is parameterized with a vertically uniform mixing ratio, while FeH is represented by a simplified vertical profile. Consequently, the retrieval cannot explicitly reproduce the pressure-dependent abundance gradients predicted by chemical equilibrium grid model. Instead, when cloud variability shifts the photosphere, the retrieval compensates by adjusting the retrieved TiO and FeH abundances. The retrieved TiO and FeH abundance perturbations are best interpreted as effective photospheric abundance changes caused by cloud-induced shifts in the photosphere, rather than as evidence for intrinsic chemical abundance changes at a fixed pressure level. Overall, the variability of LSR~J1835+3259 appears to be driven by two primary mechanisms. The first operates in the upper atmosphere and is characterized by coupled variations in temperature and H$^{-}$ opacity, consistent with localized energy deposition processes from auroral activity. The second operates deeper in the atmosphere and involves changes in cloud structure, which modulate the observed abundances of condensate-sensitive species such as TiO and FeH.

\section{Connecting retrieved variability with auroral electron precipitation}\label{auroral}

Auroral electron precipitation can heat the upper atmosphere through
collisional processes and may also alter the H$^{-}$ abundance.
The ultimate origin of the plasma supplying the proposed auroral
currents in LSR~J1835+3259 remains uncertain. Simultaneous radio and
optical observations support an interpretation involving
magnetospheric electron acceleration and atmospheric precipitation
\citep{hallinan2015magnetospherically}, while resolved radio imaging
reveals a persistent population of energetic electrons trapped in
a radiation belt \citep{kao2023resolved}. These observations establish
the presence of magnetospheric electrons but do not uniquely
identify their source or the energy distribution of the
precipitating population. Proposed drivers include rotation-powered
magnetosphere--ionosphere coupling and interaction with the
surrounding interstellar medium
\citep{nichols2012origin,turnpenney2017auroral}.

The co-evolution of temperature and H$^{-}$ abundance identified in
the preceding section motivates an exploration of auroral electron
precipitation as a possible common driver. We consider two
questions: (1) how does the radiative power contrast associated
with the retrieved temperature variability compare with estimates
of the available auroral power? and (2) what electron energies
would be required to penetrate to the pressures associated with
the retrieved H$^{-}$ perturbation? These comparisons provide
initial tests of the auroral interpretation.

\subsection{Radiative power contrast associated with temperature variability}

Our retrievals indicate a temperature perturbation of approximately
110~K in the upper atmosphere, extending down to pressures of
$\sim 10^{-1}$~bar. To explore its energetic implications, we calculated
the contrast in emergent radiative power between the hot and cool
atmospheric states. We selected the profiles corresponding to the
maximum and minimum upper-atmospheric temperatures, shown in the left
panel of Figure~\ref{fig:lsr_heating}. For each profile, we computed
the emergent spectrum over $0.7$--$20\,\mu\mathrm{m}$ while holding
the remaining baseline atmospheric and geometric parameters fixed,
including gravity, radius, abundance profiles, and cloud properties.
This isolates the radiative effect of the retrieved temperature
perturbation. As shown in the right panel of
Figure~\ref{fig:lsr_heating}, the hot state emits more radiation than
the cool state. Integrating
the spectral difference over this wavelength range and scaling
by the surface area implied by the retrieved radius yields a
radiative power contrast of $1.9\times10^{20}\,\mathrm{W}$.
This is not a direct estimate of the deposited heating power,
but it provides a useful scale for comparison with estimates
of the available auroral power.

\citet{hallinan2015magnetospherically} reported at least
$10^{15}\,\mathrm{W}$ of highly circularly polarized radio emission
from LSR~J1835+3259. Adopting $10^{15}\,\mathrm{W}$ as a reference
radio power and assuming a radio emission efficiency of
$10^{-2}$--$10^{-4}$ gives an electron-beam power of approximately
$10^{17}$--$10^{19}\,\mathrm{W}$, below the calculated radiative
contrast. If the entire contrast were supplied by electron-beam
heating, this reference radio power would imply a radio emission
efficiency of approximately $5\times10^{-6}$. This is lower than
the efficiency of approximately $10^{-4}$ associated with Jupiter's
auroral oval, where most of the precipitating electron energy is
dissipated in the atmosphere and radiated at infrared, far-ultraviolet,
and optical wavelengths \citep{bhardwaj2000auroral}.

The available spectroscopic evidence does not indicate stronger
auroral activity during the JWST observations than during the earlier
observations. The NIRISS spectra show weaker H$\alpha$ emission than
the earlier dataset, and no direct signatures of H$_3^+$ emission
or hydronium absorption have been identified \citep{pike2026jwst}.
However, these diagnostics do not directly constrain the precipitating
electron-beam power, and the absence of simultaneous radio observations
precludes a direct comparison with the radio-inferred energy budget.
If electron precipitation cannot fully account for the inferred
thermal variability, additional heating or atmospheric energy
transport may contribute. Possible mechanisms include Joule heating \citep{muller2019atmospheric,muller2025temperatures} and acoustic-wave dissipation \citep{narain1996chromospheric}.
Related challenges have been identified for other ultracool dwarfs.
The beam models explored by \citet{zuckerman2026can} produced
temperature inversions at lower pressures than those inferred from
retrievals for two other ultracool dwarfs. Similarly,
\citet{smith2026understanding} found that reproducing the thermal
inversion in CWISEP J1935-1546 requires substantially greater energy deposition
than predicted by the brown dwarf auroral-heating models.

We note that the calculation in this subsection describes the difference in emergent radiative power between the two atmospheric state. It is not a direct estimate of deposited heating power. Relating it to a heating requirement would need detailed coupled
calculations of electron-beam deposition and atmospheric energy
balance, comparing heated and unheated atmospheres at the same
intrinsic flux \citep{zuckerman2026can,smith2026understanding}.

\begin{figure*}
	\includegraphics[width=2.0\columnwidth]{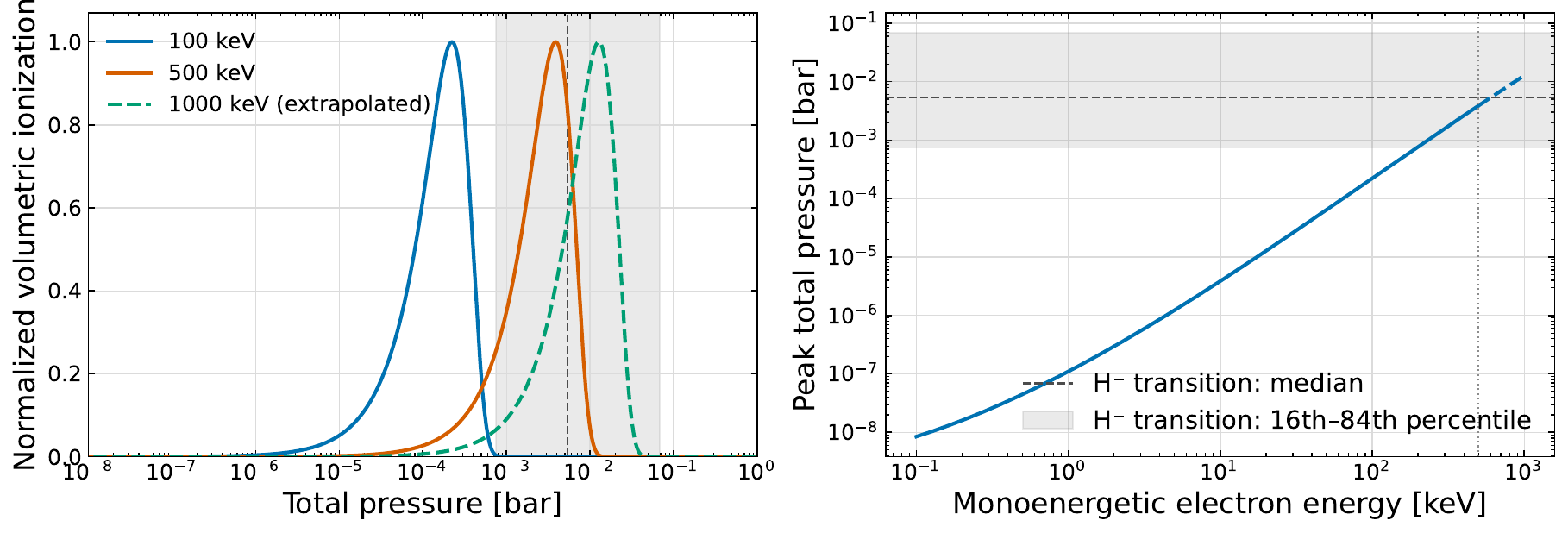}
    \caption{Atmospheric penetration of monoenergetic electron beams compared with the inferred $\mathrm{H}^{-}$ perturbation pressure range in LSR~J1835+3259. Left: Normalized volumetric $\mathrm{H}_2$ ionization profiles for incident electron energies of 100, 500, and 1000~keV. Right: Pressure of peak volumetric ionization as a function of electron energy. The shaded region marks the marginal 16th--84th percentile interval of the $\mathrm{H}^{-}$ transition pressure, while horizontal or vertical dashed lines indicate its median. Dashed coloured curves indicate extrapolation beyond the published energy range of 0.1--500~keV.}
    \label{fig:electron_penetration}
\end{figure*}

\subsection{Auroral electron penetration depth}
\label{sec:electron_penetration}

The retrieved H$^{-}$ abundance perturbation is centred near
$10^{-2.2}$~bar. We therefore assess whether auroral electrons
could penetrate to pressures comparable to this inferred
transition. We use the H$_2$ ionization parameterization of
\citet{zuckerman2026simulations}\footnote{\url{https://github.com/annazuckerman/auroral_electron_beam_simulation/}} to calculate volumetric ionization
profiles for monoenergetic electron beams. We adopt a hydrostatic,
isothermal atmosphere with constant gravity and composition,
using the retrieved surface gravity, $\log g=5.34$,
an H$_2$ number mixing ratio of 0.85, a mean particle mass of
$2.3m_{\mathrm H}$, and a temperature of 2000~K. The overlying
H$_2$ column is calculated from the total atmospheric pressure
using hydrostatic balance.

Figure~\ref{fig:electron_penetration} compares the predicted
ionization profiles with the retrieved pressure interval of the
H$^{-}$ perturbation. Electron beams with energies of 100 and
500~keV produce peak ionization at
$2.22\times10^{-4}$ and $3.88\times10^{-3}$~bar, respectively.
Placing the ionization peak at the median retrieved pressure of
approximately $10^{-2.2}$~bar requires an electron energy of
about 600~keV. This estimate lies beyond the published
0.1--500~keV range of the parameterization and therefore relies
on extrapolation. Extending the same calculation to
$\sim 10^{-1}$~bar, corresponding to the 84th percentile of the
retrieved transition pressure, suggests that electron energies
exceeding 1~MeV would be required. The calculation suggests it is possible to have energetic electrons ($\ge 500$~Kev) to penetrated into the retrieved non-thermal H$^{-}$ perturbation pressure level, and subsequently influence the H$^{-}$ abundances. However, the pressure associated with the retrieved H$^{-}$ perturbation does not necessarily correspond exactly to the location of peak electron-energy deposition. if the primary energy deposition occurs at shallower levels (e.g. $\sim 10^{-3}$), atmospheric mixing could transport the resulting thermal and chemical perturbations to deeper layers. The retrieved H$^{-}$ perturbation may therefore reflect both the penetration depth of the electron beam and the subsequent redistribution of heat and chemistry.

This comparison therefore serves only as a penetration consistency check as no chemical modeling on the the formation or destruction of H$^{-}$ is involved. A further test would requires coupled chemical and atmospheric
calculations to determine whether electron precipitation can
produce and maintain sufficient H$^{-}$ at the retrieved
pressures to account for the inferred near-infrared opacity
and its variability, such as \citet{pineda2024impact} did 
for H$_3^+$. Such calculations would complement the
penetration and energetic tests presented here.

\section{Summary}\label{sec:sum}

Extending on previous independent atmospheric retrievals of the two extreme-amplitude spectra of LSR~J1835+3259, we perform a time-resolved atmospheric retrieval analysis of the full JWST/NIRISS-SOSS time-series dataset of this auroral brown dwarf. By quantifying variations in atmospheric parameters and examining their phase relationships, we obtain new constraints on the thermal, chemical, and cloud processes shaping the observed rotational variability. Our main results are summarized below:

\textbf{1. Global variability drivers} \\
The variability of LSR~J1835+3259 is best described by a combination of a $\sim$110~K temperature perturbation in the upper atmosphere (extending from $\sim 10^{-4}$ to $\sim 10^{-1}$~bar) and time-dependent abundances of $\mathrm{H}^{-}$, TiO, FeH, H$_2$O, and alkali species, together with variations in cloud optical depth and vertical structure.

\textbf{2. Upper atmosphere variability mechanism} \\
The thermal-enhanced $\mathrm{H}^{-}$ due to temperature perturbation has already be included in the spectra model before applying additional $\mathrm{H}^{-}$ perturbation. This temperature perturbation of 110 K on it's own is insufficient to thermodynamically in equilibrium change the H- abundance by the observed amount (see paper I). $\mathrm{H}^{-}$ exhibits the largest variability among all retrieved species ($\mathrm{H}^{-}_{\mathrm{var}} = 1.98^{+0.005}_{-0.003}$) and varies in phase with temperature, with higher temperatures corresponding to enhanced $\mathrm{H}^{-}$ opacity. This tight correlation indicates a common physical origin, with auroral activity provide a plausible explanation. The precipitating auroral electrons could deposit energy in the upper atmosphere, simultaneously heat the gas and enhancing $\mathrm{H}^{-}$ production. 

The retrieved pressure level of the temperature perturbation likely traces the penetration depth of these energetic electrons. The non-thermal H$^{-}$ perturbation centered around pressure level $10^{-2.2}$~bar, and require energetic electrons ($\ge 500$~Kev) to penetrated into the retrieved pressure level  while the pressure associated with the retrieved H$^{-}$ perturbation does not necessarily correspond exactly to the location of peak electron-energy deposition. The atmospheric mixing could transport the thermal and chemical perturbations to deeper layers. The energy budget needed to drive the retrieved 110k upper atmosphere temperature perturbation exceed the radio emission-derived energy budget of auroral electron beam, which may suggest additional heating mechanism may happen in the atmosphere A further coupled chemical and atmospheric
calculations are needed to determine whether electron precipitation can
produce and maintain sufficient H$^{-}$ at the retrieved
pressures to account for the inferred near-infrared opacity
and its variability to complete the retrieved co-evolving  temperature and $\mathrm{H}^{-}$ perturbations.

\textbf{3. Chemical variability and cloud dynamics} \\
$\mathrm{TiO}$ and $\mathrm{FeH}$ exhibit moderate variability ($\mathrm{TiO}_{\mathrm{var}} = 0.19 \pm 0.002$; $\mathrm{FeH}_{\mathrm{var}} = 0.12 \pm 0.001$), while alkali species (Na and K) vary at the $\sim$0.1~dex level. In contrast, $\mathrm{H_2O}$ shows only minimal variation ($\mathrm{H_2O}_{\mathrm{var}} \approx 0.036$). These trends are broadly consistent with those inferred from the extrema analysis in Paper~I \citep{Wang2026b}. Within our adopted parameterisation, cloud variability is dominated by changes in optical thickness and vertical structure. The cloud optical depth varies significantly ($\tau_{\mathrm{pcs,var}} = 18.02^{+0.16}_{-0.18}$), accompanied by shifts in the cloud-base pressure ($\log P_{\mathrm{pcs,var}} = 0.12 \pm 0.0006$). The cloud covering fraction remains nearly constant, with a baseline value of 0.46 and only $\sim$2\% variability. These results favour changes in vertical cloud structure over changes in cloud coverage within our model. Although our retrievals favour a deep cloud-opacity component that contributes to the observed spectral variability, the physical identity of the condensates remains uncertain. Moreover, localised cool magnetic spots could reduce the emergent flux as they rotate into and out of view, producing spectral changes that partially mimic variations in cloud opacity or coverage. The inferred cloud variations should therefore be interpreted within the assumptions of our model. Distinguishing cloud variability from the effects of cool magnetic spots requires forward models that explicitly account for horizontal temperature heterogeneity.

\textbf{4. Coupled variability across atmospheric layers} \\
The observed variability reflects co-evolving processes across atmospheric layers. In the upper atmosphere, temperature and $\mathrm{H}^{-}$ variations evolve in phase, consistent with auroral modulation. In deeper layers, changes in cloud structure shift the photosphere vertically, modulating the observed abundances of condensate-sensitive species such as $\mathrm{TiO}$ and $\mathrm{FeH}$.  
Specifically, $\mathrm{TiO}$ varies in phase with cloud optical thickness, while $\mathrm{FeH}$ varies in anti-phase. As cloud opacity increases, the photosphere shifts to lower pressures, probing regions with enhanced $\mathrm{TiO}$ and depleted $\mathrm{FeH}$.

In summary, our retrievals suggest that the variability of LSR~J1835+3259 reflects two components: (1) co-evolving temperature perturbations of approximately 110~K and substantial non-thermal changes in $\mathrm{H}^{-}$ abundance at pressures below 0.1~bar, potentially associated with auroral activity; and (2) variations in deeper cloud structures, which modulate the emergent spectrum and the apparent abundances of condensate-sensitive species. The inferred cloud variability could arise from atmospheric circulation or convective motions that alter condensation, evaporation, and vertical particle transport. Alternatively, unmodeled temperature heterogeneity associated with local magnetic activity could produce spectral signatures that partially mimic changes in cloud properties. Together, these processes broadly reproduce the amplitude and spectral structure of the observed variability, although the origin of the coupled temperature and $\mathrm{H}^{-}$ variations remains uncertain. Three-dimensional general circulation models (3D GCMs) demonstrate that chemical composition, cloud properties, and thermal structure can evolve together to produce complex, spatially correlated features in brown dwarf atmospheres \citep{tan2019atmospheric,tan2021atmospheric_b,tan2021atmospheric_a,lee2023dynamically,lee2024dynamically}. In this context, our results highlight the ability of time-resolved retrievals to constrain phase relationships among chemistry, temperature, and clouds, providing diagnostics for testing candidate mechanisms of spectral variability. By jointly analysing variability amplitudes and phase shifts, \texttt{Tempawral} offers a comprehensive view of atmospheric variability in ultracool dwarfs.

\section*{Acknowledgements}
FW and BB acknowledge support from UK Research and Innovation Science and Technology Facilities Council [ST/X001091/1].
\section*{Data Availability}
The JWST/NIRISS-SOSS data used in this
work were obtained under JWST programme 1874 and are publicly
available through the Mikulski Archive for Space Telescopes (MAST)
at \url{https://doi.org/10.17909/vab4-my53}.
 


\bibliographystyle{mnras}
\bibliography{example} 

@article{osorio2006spectroscopic,
  title={Spectroscopic rotational velocities of brown dwarfs},
  author={Osorio, MR Zapatero and Mart{\'\i}n, EL and Bouy, H and Tata, R and Deshpande, R and Wainscoat, RJ},
  journal={The Astrophysical Journal},
  volume={647},
  number={2},
  pages={1405},
  year={2006},
  publisher={IOP Publishing}
}

@article{snellen2014fast,
  title={Fast spin of the young extrasolar planet $\beta$ Pictoris b},
  author={Snellen, Ignas AG and Brandl, Bernhard R and De Kok, Remco J and Brogi, Matteo and Birkby, Jayne and Schwarz, Henriette},
  journal={Nature},
  volume={509},
  number={7498},
  pages={63--65},
  year={2014},
  publisher={Nature Publishing Group UK London}
}

@article{bryan2020worlds,
  title={As the worlds turn: constraining spin evolution in the planetary-mass regime},
  author={Bryan, Marta L and Ginzburg, Sivan and Chiang, Eugene and Morley, Caroline and Bowler, Brendan P and Xuan, Jerry W and Knutson, Heather A},
  journal={The Astrophysical Journal},
  volume={905},
  number={1},
  pages={37},
  year={2020},
  publisher={IOP Publishing}
}

@article{tannock2021weather,
  title={Weather on other worlds. V. the three most rapidly rotating Ultra-cool Dwarfs},
  author={Tannock, Megan E and Metchev, Stanimir and Heinze, Aren and Miles-P{\'a}ez, Paulo A and Gagn{\'e}, Jonathan and Burgasser, Adam and Marley, Mark S and Apai, D{\'a}niel and Su{\'a}rez, Genaro and Plavchan, Peter},
  journal={The Astronomical Journal},
  volume={161},
  number={5},
  pages={224},
  year={2021},
  publisher={IOP Publishing}
}

@article{vos2022let,
  title={Let the great world spin: revealing the stormy, turbulent nature of young giant exoplanet analogs with the Spitzer Space Telescope},
  author={Vos, Johanna M and Faherty, Jacqueline K and Gagn{\'e}, Jonathan and Marley, Mark and Metchev, Stanimir and Gizis, John and Rice, Emily L and Cruz, Kelle},
  journal={The Astrophysical Journal},
  volume={924},
  number={2},
  pages={68},
  year={2022},
  publisher={IOP Publishing}
}

@article{radigan2014independent,
  title={An independent analysis of the brown dwarf atmosphere monitoring (BAM) data: large-amplitude variability is rare outside the L/T transition},
  author={Radigan, Jacqueline},
  journal={The Astrophysical Journal},
  volume={797},
  number={2},
  pages={120},
  year={2014},
  publisher={IOP Publishing}
}

@article{metchev2015weather,
  title={Weather on other worlds. II. Survey results: spots are ubiquitous on L and T dwarfs},
  author={Metchev, Stanimir A and Heinze, Aren and Apai, D{\'a}niel and Flateau, Davin and Radigan, Jacqueline and Burgasser, Adam and Marley, Mark S and Artigau, {\'E}tienne and Plavchan, Peter and Goldman, Bertrand},
  journal={The Astrophysical Journal},
  volume={799},
  number={2},
  pages={154},
  year={2015},
  publisher={IOP Publishing}
}

@article{apai2013hst,
  title={HST spectral mapping of L/T transition brown dwarfs reveals cloud thickness variations},
  author={Apai, D{\'a}niel and Radigan, Jacqueline and Buenzli, Esther and Burrows, Adam and Reid, Iain Neill and Jayawardhana, Ray},
  journal={The Astrophysical Journal},
  volume={768},
  number={2},
  pages={121},
  year={2013},
  publisher={IOP Publishing}
}

@article{robinson2014temperature,
  title={Temperature fluctuations as a source of brown dwarf variability},
  author={Robinson, Tyler D and Marley, Mark S},
  journal={The Astrophysical Journal},
  volume={785},
  number={2},
  pages={158},
  year={2014},
  publisher={IOP Publishing}
}

@article{tremblin2016cloudless,
  title={Cloudless atmospheres for L/T dwarfs and extrasolar giant planets},
  author={Tremblin, Pascal and Amundsen, David Sk{\aa}lid and Chabrier, G and Baraffe, I and Drummond, B and Hinkley, Sasha and Mourier, P and Venot, Olivia},
  journal={The Astrophysical journal letters},
  volume={817},
  number={2},
  pages={L19},
  year={2016},
  publisher={IOP Publishing}
}

@article{apai2017zones,
  title={Zones, spots, and planetary-scale waves beating in brown dwarf atmospheres},
  author={Apai, Daniel and Karalidi, Theodora and Marley, MS and Yang, Hao and Flateau, Davin and Metchev, Stanimir and Cowan, NB and Buenzli, Esther and Burgasser, Adam J and Radigan, Jacqueline and others},
  journal={Science},
  volume={357},
  number={6352},
  pages={683--687},
  year={2017},
  publisher={American Association for the Advancement of Science}
}

@article{manjavacas2017cloud,
  title={Cloud Atlas: Discovery of Rotational Spectral Modulations in a Low-mass, L-type Brown Dwarf Companion to a Star},
  author={Manjavacas, Elena and Apai, D{\'a}niel and Zhou, Yifan and Karalidi, Theodora and Lew, Ben WP and Schneider, Glenn and Cowan, Nicolas and Metchev, Stan and Miles-P{\'a}ez, Paulo A and Burgasser, Adam J and others},
  journal={The Astronomical Journal},
  volume={155},
  number={1},
  pages={11},
  year={2017},
  publisher={IOP Publishing}
}

@article{lew2020cloud,
  title={Cloud Atlas: Unraveling the vertical cloud structure with the time-series spectrophotometry of an unusually red brown dwarf},
  author={Lew, Ben WP and Apai, D{\'a}niel and Marley, Mark and Saumon, Didier and Schneider, Glenn and Zhou, Yifan and Cowan, Nicolas B and Karalidi, Theodora and Manjavacas, Elena and Bedin, LR and others},
  journal={The Astrophysical Journal},
  volume={903},
  number={1},
  pages={15},
  year={2020},
  publisher={IOP Publishing}
}

@article{zhou2020spectral,
  title={Spectral Variability of VHS J1256--1257b from 1 to 5 $\mu$m},
  author={Zhou, Yifan and Bowler, Brendan P and Morley, Caroline V and Apai, D{\'a}niel and Kataria, Tiffany and Bryan, Marta L and Benneke, Bj{\"o}rn},
  journal={The Astronomical Journal},
  volume={160},
  number={2},
  pages={77},
  year={2020},
  publisher={IOP Publishing}
}

@article{cushing2016first,
  title={THE FIRST DETECTION OF PHOTOMETRIC VARIABILITY IN AY DWARF: WISE J140518. 39+ 553421.3},
  author={Cushing, Michael C and Hardegree-Ullman, Kevin K and Trucks, Jesica L and Morley, Caroline V and Gizis, John E and Marley, Mark S and Fortney, Jonathan J and Kirkpatrick, J Davy and Gelino, Christopher R and Mace, Gregory N and others},
  journal={The Astrophysical Journal},
  volume={823},
  number={2},
  pages={152},
  year={2016},
  publisher={IOP Publishing}
}

@article{leggett2016observed,
  title={Observed variability at 1 and 4 $\mu$m in the Y0 brown dwarf WISEP J173835. 52+ 273258.9},
  author={Leggett, Sandy K and Cushing, Michael C and Hardegree-Ullman, Kevin K and Trucks, Jesica L and Marley, Mark S and Morley, Caroline V and Saumon, Didier and Carey, Sean J and Fortney, Jonathan J and Gelino, Chris R and others},
  journal={The Astrophysical Journal},
  volume={830},
  number={2},
  pages={141},
  year={2016},
  publisher={IOP Publishing}
}

@article{hallinan2015magnetospherically,
  title={Magnetospherically driven optical and radio aurorae at the end of the stellar main sequence},
  author={Hallinan, G and Littlefair, SP and Cotter, G and Bourke, S and Harding, LK and Pineda, JS and Butler, RP and Golden, A and Basri, Gibor and Doyle, JG and others},
  journal={Nature},
  volume={523},
  number={7562},
  pages={568--571},
  year={2015},
  publisher={Nature Publishing Group UK London}
}

@article{tan2021atmospheric,
  title={Atmospheric circulation of brown dwarfs and directly imaged exoplanets driven by cloud radiative feedback: effects of rotation},
  author={Tan, Xianyu and Showman, Adam P},
  journal={Monthly Notices of the Royal Astronomical Society},
  volume={502},
  number={1},
  pages={678--699},
  year={2021},
  publisher={Oxford University Press}
}

@article{zhang2014atmospheric,
  title={Atmospheric circulation of brown dwarfs: jets, vortices, and time variability},
  author={Zhang, Xi and Showman, Adam P},
  journal={The Astrophysical Journal Letters},
  volume={788},
  number={1},
  pages={L6},
  year={2014},
  publisher={IOP Publishing}
}

@article{kao2016auroral,
  title={Auroral radio emission from late L and T dwarfs: a new constraint on dynamo theory in the substellar regime},
  author={Kao, Melodie M and Hallinan, Gregg and Pineda, J Sebastian and Escala, Ivanna and Burgasser, Adam and Bourke, Stephen and Stevenson, David},
  journal={The Astrophysical Journal},
  volume={818},
  number={1},
  pages={24},
  year={2016},
  publisher={IOP Publishing}
}

@article{kao2018strongest,
  title={The strongest magnetic fields on the coolest brown dwarfs},
  author={Kao, Melodie M and Hallinan, Gregg and Pineda, J Sebastian and Stevenson, David and Burgasser, Adam},
  journal={The Astrophysical Journal Supplement Series},
  volume={237},
  number={2},
  pages={25},
  year={2018},
  publisher={IOP Publishing}
}

@article{morley2014spectral,
  title={Spectral variability from the patchy atmospheres of T and Y dwarfs},
  author={Morley, Caroline V and Marley, Mark S and Fortney, Jonathan J and Lupu, Roxana},
  journal={The Astrophysical Journal Letters},
  volume={789},
  number={1},
  pages={L14},
  year={2014},
  publisher={IOP Publishing}
}

@article{mccarthy2025jwst,
  title={The JWST weather report from the isolated exoplanet analog SIMP 0136+ 0933: Pressure-dependent variability driven by multiple mechanisms},
  author={McCarthy, Allison M and Vos, Johanna M and Muirhead, Philip S and Biller, Beth A and Morley, Caroline V and Faherty, Jacqueline and Burningham, Ben and Calamari, Emily and Cowan, Nicolas B and Cruz, Kelle L and others},
  journal={The Astrophysical Journal Letters},
  volume={981},
  number={2},
  pages={L22},
  year={2025},
  publisher={IOP Publishing}
}

@article{faherty2024methane,
  title={Methane emission from a cool brown dwarf},
  author={Faherty, Jacqueline K and Burningham, Ben and Gagn{\'e}, Jonathan and Su{\'a}rez, Genaro and Vos, Johanna M and Alejandro Merchan, Sherelyn and Morley, Caroline V and Rowland, Melanie and Lacy, Brianna and Kiman, Rocio and others},
  journal={Nature},
  volume={628},
  number={8008},
  pages={511--514},
  year={2024},
  publisher={Nature Publishing Group UK London}
}

@article{nasedkin2025jwst,
  title={The JWST Weather Report: retrieving temperature variations, auroral heating, and static cloud coverage on SIMP-0136},
  author={Nasedkin, Evert and Schrader, Merle and Vos, Johanna M and Biller, Beth and Burningham, Ben and Cowan, Nicolas B and Faherty, Jacqueline and Gonzales, Eileen and Lam, Madeline B and McCarthy, Allison M and others},
  journal={arXiv preprint arXiv:2507.07772},
  year={2025}
}

@article{nichols2025dynamic,
  title={Dynamic infrared aurora on Jupiter},
  author={Nichols, JD and King, ORT and Clarke, JT and de Pater, I and Fletcher, LN and Melin, H and Moore, L and Tao, C and Yeoman, TK},
  journal={Nature Communications},
  volume={16},
  number={1},
  pages={3907},
  year={2025},
  publisher={Nature Publishing Group UK London}
}

@article{wang2026tempawral,
  title={Tempawral: A time-resolved retrieval framework for variable brown dwarfs and exoplanets},
  author={Wang, Fei and Burningham, Ben and Littlefair, Stuart and Artigau, Etienne and Fujii, Yuka and Faherty, Jacqueline K and Vos, Johanna M},
  journal={Monthly Notices of the Royal Astronomical Society},
  pages={stag392},
  year={2026},
  publisher={Oxford University Press}
}

@article{feroz2009multinest,
  title={MultiNest: an efficient and robust Bayesian inference tool for cosmology and particle physics},
  author={Feroz, Farhan and Hobson, MP and Bridges, Michael},
  journal={Monthly Notices of the Royal Astronomical Society},
  volume={398},
  number={4},
  pages={1601--1614},
  year={2009},
  publisher={Blackwell Publishing Ltd Oxford, UK}
}

@article{buchner2014x,
  title={X-ray spectral modelling of the AGN obscuring region in the CDFS: Bayesian model selection and catalogue},
  author={Buchner, J and Georgakakis, A and Nandra, K and Hsu, L and Rangel, C and Brightman, M and Merloni, A and Salvato, M and Donley, J and Kocevski, D},
  journal={Astronomy \& Astrophysics},
  volume={564},
  pages={A125},
  year={2014},
  publisher={EDP Sciences}
}

@article{pineda2017panchromatic,
  title={A panchromatic view of brown dwarf aurorae},
  author={Pineda, J Sebastian and Hallinan, Gregg and Kao, Melodie M},
  journal={The Astrophysical Journal},
  volume={846},
  number={1},
  pages={75},
  year={2017},
  publisher={IOP Publishing}
}

@article{gibbs2022limits,
  title={Limits on the auroral generation of H3+ in brown dwarf and extrasolar giant planet atmospheres with the Keck Near Infrared Echelle Spectrograph},
  author={Gibbs, Aidan and Fitzgerald, Michael P},
  journal={The Astronomical Journal},
  volume={164},
  number={2},
  pages={63},
  year={2022},
  publisher={The American Astronomical Society}
}

@article{pineda2024impact,
  title={Impact of Electron Precipitation on Brown Dwarf Atmospheres and the Missing Auroral H 3+ Emission},
  author={Pineda, J Sebastian and Hallinan, Gregg and Desert, Jean-Michel and Harding, Leon K},
  journal={The Astrophysical Journal},
  volume={966},
  number={1},
  pages={58},
  year={2024},
  publisher={The American Astronomical Society}
}

@article{sinclair2017jupiter,
  title={Jupiter’s auroral-related stratospheric heating and chemistry I: analysis of Voyager-IRIS and Cassini-CIRS spectra},
  author={Sinclair, JA and Orton, GS and Greathouse, TK and Fletcher, LN and Moses, JI and Hue, V and Irwin, PGJ},
  journal={Icarus},
  volume={292},
  pages={182--207},
  year={2017},
  publisher={Elsevier}
}

@article{sinclair2018jupiter,
  title={Jupiter’s auroral-related stratospheric heating and chemistry II: analysis of IRTF-TEXES spectra measured in December 2014},
  author={Sinclair, JA and Orton, GS and Greathouse, TK and Fletcher, Leigh N and Moses, JI and Hue, V and Irwin, PGJ},
  journal={Icarus},
  volume={300},
  pages={305--326},
  year={2018},
  publisher={Elsevier}
}

@article{rodriguez2024temperature,
  title={Temperature and composition disturbances in the southern auroral region of Jupiter revealed by JWST/MIRI},
  author={Rodr{\'\i}guez-Ovalle, Pablo and Fouchet, Thierry and Guerlet, Sandrine and Cavali{\'e}, Thibault and Hue, Vincent and L{\'o}pez-Puertas, Manuel and Lellouch, Emmanuel and Sinclair, James A and de Pater, Imke and Fletcher, Leigh N and others},
  journal={Journal of Geophysical Research: Planets},
  volume={129},
  number={6},
  pages={e2024JE008299},
  year={2024},
  publisher={Wiley Online Library}
}

@article{lodders2002atmospheric,
  title={Atmospheric chemistry in giant planets, brown dwarfs, and low-mass dwarf stars: I. Carbon, nitrogen, and oxygen},
  author={Lodders, Katharina and Fegley Jr, Bruce},
  journal={Icarus},
  volume={155},
  number={2},
  pages={393--424},
  year={2002},
  publisher={Elsevier}
}

@article{visscher2006atmospheric,
  title={Atmospheric chemistry in giant planets, brown dwarfs, and low-mass dwarf stars. II. Sulfur and phosphorus},
  author={Visscher, Channon and Lodders, Katharina and Fegley, Jr, Bruce},
  journal={The Astrophysical Journal},
  volume={648},
  number={2},
  pages={1181--1195},
  year={2006}
}

@article{visscher2010deep,
  title={The deep water abundance on Jupiter: New constraints from thermochemical kinetics and diffusion modeling},
  author={Visscher, Channon and Moses, Julianne I and Saslow, Sarah A},
  journal={Icarus},
  volume={209},
  number={2},
  pages={602--615},
  year={2010},
  publisher={Elsevier}
}

@article{visscher2012chemical,
  title={Chemical timescales in the atmospheres of highly eccentric exoplanets},
  author={Visscher, Channon},
  journal={The Astrophysical Journal},
  volume={757},
  number={1},
  pages={5},
  year={2012},
  publisher={The American Astronomical Society}
}

@article{marley2021sonora,
  title={The Sonora brown dwarf atmosphere and evolution models. I. Model description and application to cloudless atmospheres in rainout chemical equilibrium},
  author={Marley, Mark S and Saumon, Didier and Visscher, Channon and Lupu, Roxana and Freedman, Richard and Morley, Caroline and Fortney, Jonathan J and Seay, Christopher and Smith, Adam JRW and Teal, DJ and others},
  journal={The Astrophysical Journal},
  volume={920},
  number={2},
  pages={85},
  year={2021},
  publisher={The American Astronomical Society}
}

@article{tan2019atmospheric,
  title={Atmospheric variability driven by radiative cloud feedback in brown dwarfs and directly imaged extrasolar giant planets},
  author={Tan, Xianyu and Showman, Adam P},
  journal={The Astrophysical Journal},
  volume={874},
  number={2},
  pages={111},
  year={2019},
  publisher={The American Astronomical Society}
}

@article{tan2021atmospheric_a,
  title={Atmospheric circulation of brown dwarfs and directly imaged exoplanets driven by cloud radiative feedback: global and equatorial dynamics},
  author={Tan, Xianyu and Showman, Adam P},
  journal={Monthly Notices of the Royal Astronomical Society},
  volume={502},
  number={2},
  pages={2198--2219},
  year={2021},
  publisher={Oxford University Press}
}

@article{tan2021atmospheric_b,
  title={Atmospheric circulation of brown dwarfs and directly imaged exoplanets driven by cloud radiative feedback: effects of rotation},
  author={Tan, Xianyu and Showman, Adam P},
  journal={Monthly Notices of the Royal Astronomical Society},
  volume={502},
  number={1},
  pages={678--699},
  year={2021},
  publisher={Oxford University Press}
}

@article{lee2023dynamically,
  title={Dynamically coupled kinetic chemistry in brown dwarf atmospheres--I. Performing global scale kinetic modelling},
  author={Lee, Elspeth KH and Tan, Xianyu and Tsai, Shang-Min},
  journal={Monthly Notices of the Royal Astronomical Society},
  volume={523},
  number={3},
  pages={4477--4491},
  year={2023},
  publisher={Oxford University Press}
}

@article{lee2024dynamically,
  title={Dynamically coupled kinetic chemistry in brown dwarf atmospheres--II. Cloud and chemistry connections in directly imaged sub-Jupiter exoplanets},
  author={Lee, Elspeth KH and Tan, Xianyu and Tsai, Shang-Min},
  journal={Monthly Notices of the Royal Astronomical Society},
  volume={529},
  number={3},
  pages={2686--2701},
  year={2024},
  publisher={Oxford University Press}
}

@article{berger2008simultaneous,
  title={Simultaneous multiwavelength observations of magnetic activity in ultracool dwarfs. II. Mixed trends in VB 10 and LSR 1835+ 32 and the possible role of rotation},
  author={Berger, E and Basri, Gibor and Gizis, JE and Giampapa, MS and Rutledge, RE and Liebert, J and Mart{\'\i}n, E and Fleming, TA and Johns-Krull, CM and Phan-Bao, N and others},
  journal={The Astrophysical Journal},
  volume={676},
  number={2},
  pages={1307--1318},
  year={2008}
}

@article{vanderburg2016radial,
  title={Radial velocity planet detection biases at the stellar rotational period},
  author={Vanderburg, Andrew and Plavchan, Peter and Johnson, John Asher and Ciardi, David R and Swift, Jonathan and Kane, Stephen R},
  journal={Monthly Notices of the Royal Astronomical Society},
  volume={459},
  number={4},
  pages={3565--3573},
  year={2016},
  publisher={Oxford University Press}
}

@article{aigrain2012simple,
  title={A simple method to estimate radial velocity variations due to stellar activity using photometry},
  author={Aigrain, S and Pont, F and Zucker, S},
  journal={Monthly notices of the royal astronomical society},
  volume={419},
  number={4},
  pages={3147--3158},
  year={2012},
  publisher={Oxford University Press}
}

@article{line2015uniform,
  title={Uniform atmospheric retrieval analysis of ultracool dwarfs. I. Characterizing benchmarks, Gl 570D and HD 3651B},
  author={Line, Michael R and Teske, Johanna and Burningham, Ben and Fortney, Jonathan J and Marley, Mark S},
  journal={The Astrophysical Journal},
  volume={807},
  number={2},
  pages={183},
  year={2015},
  publisher={IOP Publishing}
}

@article{zuckerman2026simulations,
  title={Simulations of Electron Beam Interactions in Brown Dwarf Atmospheres},
  author={Zuckerman, Anna and Pineda, J Sebastian and Brain, David and Mang, James and Morley, Caroline V},
  journal={The Astrophysical Journal},
  volume={999},
  number={1},
  pages={26},
  year={2026},
  publisher={The American Astronomical Society}
}

@article{nichols2012origin,
  title={Origin of electron cyclotron maser induced radio emissions at ultracool dwarfs: magnetosphere--ionosphere coupling currents},
  author={Nichols, JD and Burleigh, Matthew R and Casewell, Sarah L and Cowley, Stanley WH and Wynn, Graham Anthony and Clarke, JT and West, AA},
  journal={The Astrophysical Journal},
  volume={760},
  number={1},
  pages={59},
  year={2012},
  publisher={IOP Publishing}
}

@article{iyer2026sphinx,
  title={The SPHINX M Dwarf Spectral Grid. II. New Model Atmospheres and Spectra to Derive the Fundamental Properties of Mid-to-late Type M Dwarfs},
  author={Iyer, Aishwarya R and Line, Michael R and Muirhead, Philip S and Fortney, Jonathan J and Faherty, Jacqueline K},
  journal={The Astrophysical Journal},
  volume={998},
  number={1},
  pages={88},
  year={2026},
  publisher={The American Astronomical Society}
}

@article{pike2026jwst,
  title={JWST/NIRISS-SOSS Spectroscopic Variability and Auroral Modelling of Warm Ultracool Dwarf LSR J1835+ 3259},
  author={Pike, Eleanor and Littlefair, Stuart and Pineda, J Sebastian and Kao, Melodie and Wang, Fei and Burningham, Ben and Garc{\'\i}a-{\'A}lvarez, David and Hallinan, Gregg and Morley, Caroline and Gizis, John E and others},
  journal={Monthly Notices of the Royal Astronomical Society},
  pages={stag2197},
  year={2026},
  publisher={Oxford University Press}
}

@article{Wang2026b,
  author  = {{Wang}, Fei and others},
  title   = {Atmospheric Thermal Structure and Chemistry of the Auroral Ultracool Dwarf LSR J1835+3259 I: Extreme-State Retrievals with JWST/NIRISS-SOSS},
  journal = {MNRAS},
  year    = {2026},
  note    = {in press}
}

@article{kao2023resolved,
  title={Resolved imaging confirms a radiation belt around an ultracool dwarf},
  author={Kao, Melodie M and Mioduszewski, Amy J and Villadsen, Jackie and Shkolnik, Evgenya L},
  journal={Nature},
  volume={619},
  number={7969},
  pages={272--275},
  year={2023},
  publisher={Nature Publishing Group UK, London}
}

@article{turnpenney2017auroral,
  title={Auroral radio emission from ultracool dwarfs: a Jovian model},
  author={Turnpenney, Sam and Nichols, Jonathan D and Wynn, GA and Casewell, SL},
  journal={Monthly Notices of the Royal Astronomical Society},
  volume={470},
  number={4},
  pages={4274--4284},
  year={2017},
  publisher={Oxford University Press}
}

@article{filippazzo2015fundamental,
  title={Fundamental parameters and spectral energy distributions of young and field age objects with masses spanning the stellar to planetary regime},
  author={Filippazzo, Joseph C and Rice, Emily L and Faherty, Jacqueline and Cruz, Kelle L and Van Gordon, Mollie M and Looper, Dagny L},
  journal={The Astrophysical Journal},
  volume={810},
  number={2},
  pages={158},
  year={2015},
  publisher={The American Astronomical Society}
}

@article{zuckerman2026can,
  title={Can Auroral Heating Explain Brown Dwarf Thermal Inversions?},
  author={Zuckerman, Anna and Mang, James and Pineda, J Sebastian and Morley, Caroline V and Brain, David},
  journal={The Astrophysical Journal},
  volume={1010},
  number={2},
  pages={222},
  year={2026},
  publisher={The American Astronomical Society}
}

@article{smith2026understanding,
  title={Understanding the Energy Input Required for Methane Emission on CWISEP J193518. 59-154620.3: A Comprehensive Analysis},
  author={Smith, Kayla J and Marley, Mark S and Koskinen, Tommi T and Mang, James},
  journal={The Astrophysical Journal},
  volume={1009},
  number={2},
  pages={192},
  year={2026},
  publisher={The American Astronomical Society}
}

@article{bhardwaj2000auroral,
  title={Auroral emissions of the giant planets},
  author={Bhardwaj, Anil and Gladstone, G Randall},
  journal={Reviews of Geophysics},
  volume={38},
  number={3},
  pages={295--353},
  year={2000},
  publisher={Wiley Online Library}
}

@article{muller2019atmospheric,
  title={Atmospheric waves and their possible effect on the thermal structure of Saturn's thermosphere},
  author={M{\"u}ller-Wodarg, ICF and Koskinen, TT and Moore, L and Serigano, J and Yelle, RV and H{\"o}rst, S and Waite, JH and Mendillo, M},
  journal={Geophysical Research Letters},
  volume={46},
  number={5},
  pages={2372--2380},
  year={2019},
  publisher={Wiley Online Library}
}

@article{muller2025temperatures,
  title={Temperatures of Jupiter’s upper atmosphere: The role of the planetary magnetic field},
  author={M{\"u}ller-Wodarg, Ingo CF and I{\~n}urrigarro, Peio and Moore, Luke and Koskinen, Tommi T and Medvedev, Alexander S},
  journal={The Astrophysical Journal Letters},
  volume={990},
  number={1},
  pages={L22},
  year={2025},
  publisher={The American Astronomical Society}
}

@article{narain1996chromospheric,
  title={Chromospheric and coronal heating mechanisms II},
  author={Narain, U and Ulmschneider, P},
  journal={Space Science Reviews},
  volume={75},
  number={3},
  pages={453--509},
  year={1996},
  publisher={Springer}
}



\appendix

\section{PERIOD ESTIMATE ON THE WAVELENGTH-SHIFT COEFFICIENT}

\begin{figure*}
	\includegraphics[width=1.5\columnwidth]{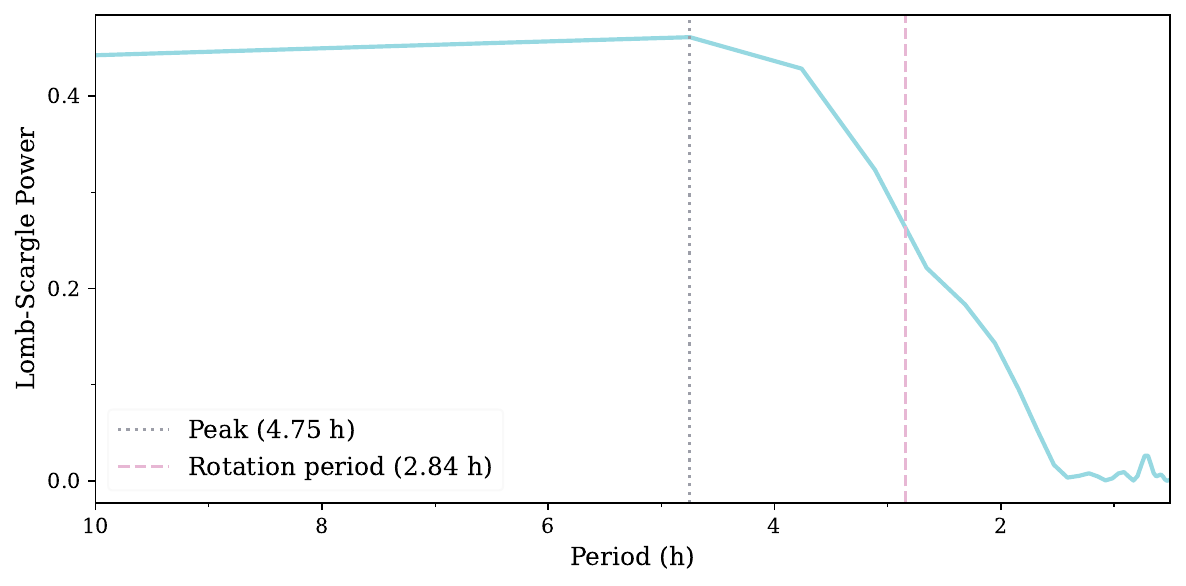}
    \caption{Lomb–Scargle periodogram of the Wavelength shift coefficient b. The periodogram was computed over periods between 0.5 and 10 h as the total observation time is 3.6 hrs (1.2 rotational pahse). The vertical dotted line marks the strongest periodogram peak at 4.75 h, while the dashed line indicates the measured rotation period of 2.84 h of LSR~J1835+3259. }
    \label{fig:lombscargle}
\end{figure*}

We computed a Lomb--Scargle periodogram of $b(t)$ (Figure~\ref{fig:lombscargle}). The strongest periodogram peak occurs at 4.75 h, which is consistent with the best-fit sinusoidal model. However, the total observing baseline is only 3.6 h, shorter than the inferred $\sim$5 h period. Consequently, neither the sinusoidal fit nor the Lomb--Scargle periodogram provides a robust constraint on the true period. The apparent preference for a $\sim$5 h modulation likely reflects the limited temporal baseline and the degeneracy between long-period variability and slowly varying trends.

\section{COMPARISON OF DATA BEFORE AND AFTER WAVELENGTH ALIGNMENT}

\begin{figure*}
	\includegraphics[width=2.1\columnwidth]{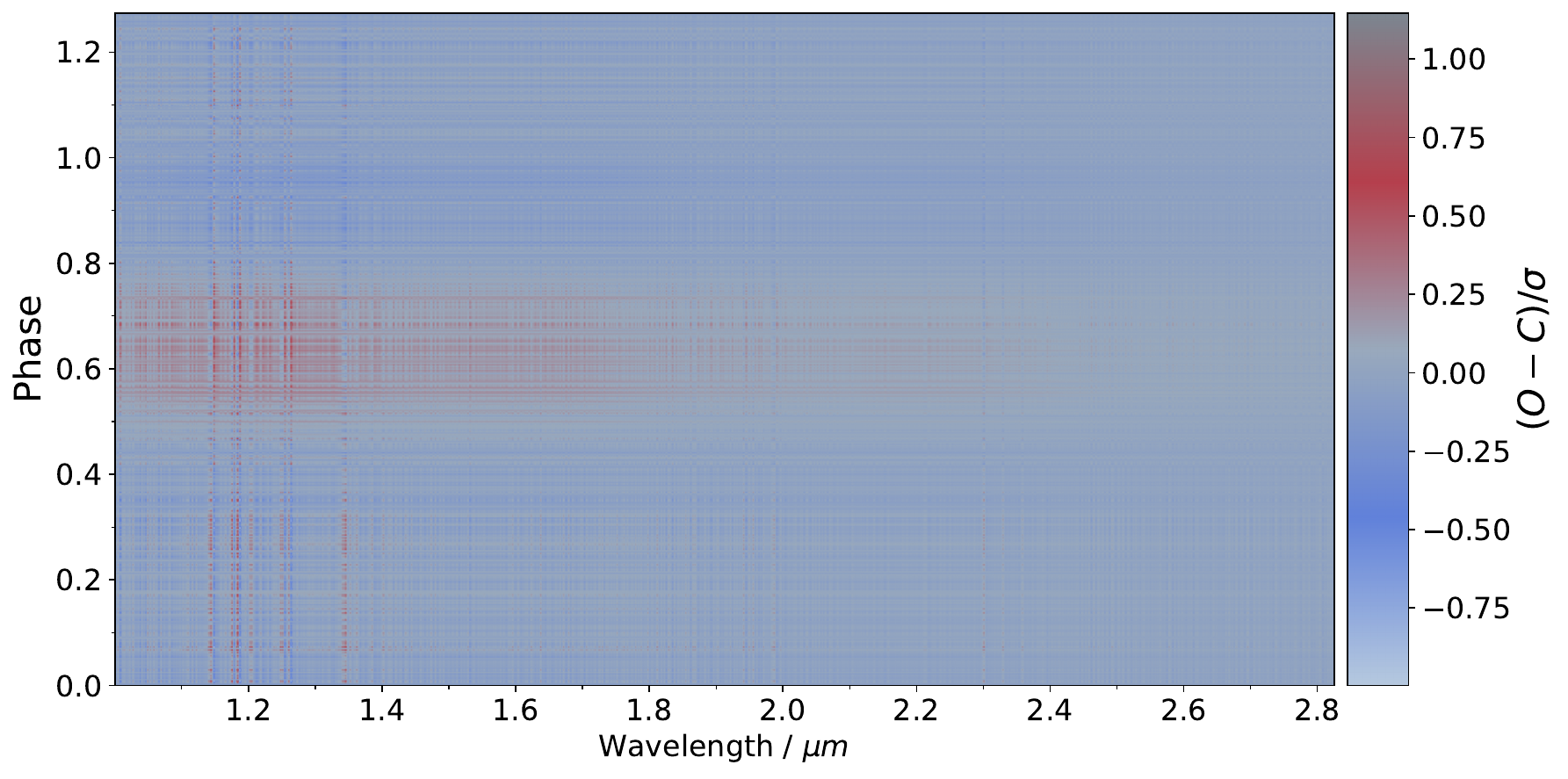}
    \caption{Comparison of dynamic spectra of LSR~J1835+3259 before and after wavelength alignment. Colours show $(\rm O-C)/\sigma$, where $O$ and $C$ denote the original and corrected fluxes, respectively, and $\sigma$ is the reported uncertainty in the original spectrum. The map highlights the spectral changes introduced by the wavelength-alignment correction relative to the observational uncertainties.}
    \label{fig:raw_corr_spectra}
\end{figure*}

To assess the effect of wavelength alignment, we compare the original
spectra with those corrected using the fitted wavelength-shift coefficient
$b(t)$. Figure~\ref{fig:raw_corr_spectra} shows the flux differences divided
by the original observational uncertainties, $(O-C)/\sigma$, illustrating
the magnitude and wavelength dependence of the correction.

\section{PCA EXPLAINED VARIANCE}

\begin{figure*}
	\includegraphics[width=1.8\columnwidth]{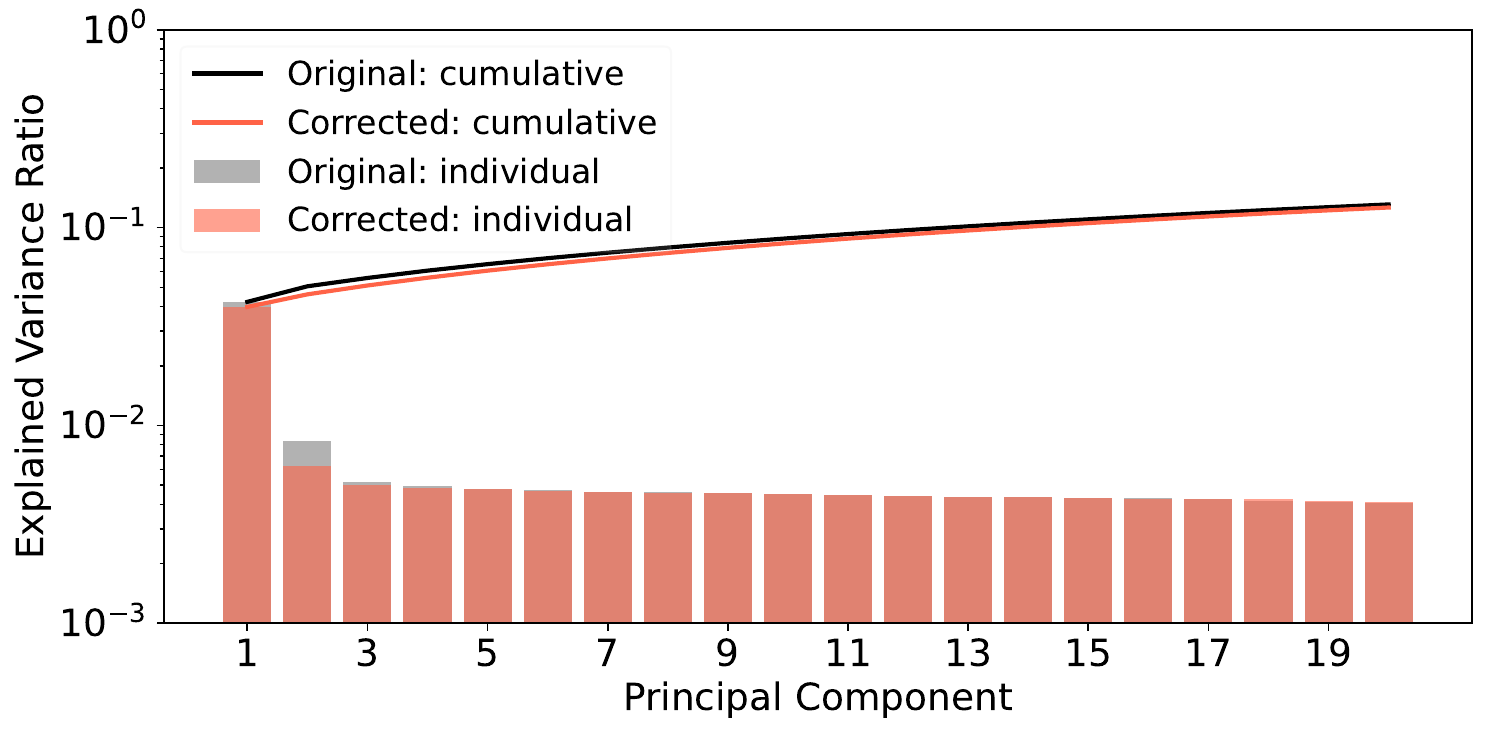}
    \caption{Individual explained variance for first 20 principal components shown as a histogram, and cumulative explained variance shown with solid lines. Only $\sim$ 5 per cent of the variance is explained by the first two components in LSR~J1835+3259 data, however, the remaining components individually contribute  $\le$ 0.5\% to the explained variance.}
    \label{fig:variance}
\end{figure*}

We applied PCA separately to the original and wavelength-aligned
time-series spectra, subtracting the temporal mean spectrum from each
dataset. The explained variance fraction of each component is its
eigenvalue divided by the sum of all eigenvalues.
Figure~\ref{fig:variance} compares the individual and cumulative
explained variance fractions for the two datasets. The first two components account for a slightly smaller fraction of the
total variance after alignment. Because these fractions are normalized
by the total variance of each dataset, this difference alone does not
quantify the instrumental contribution removed from either component.

\section{Parameter Variability Sensitivity Test}

We investigated how different atmospheric variations affect the modelled
variability spectra by progressively including groups of parameters and
comparing the resulting principal components with the observations. Starting
with H$^-$ and temperature variations, we added cloud variations, followed by
TiO and FeH, and finally Na, K and H$_2$O. At each stage, variation amplitudes
for components not yet included were set to zero. The baseline atmospheric
structure and the retained parameter values and phases were otherwise held
fixed.

\begin{figure*}
	\includegraphics[width=2.1\columnwidth]{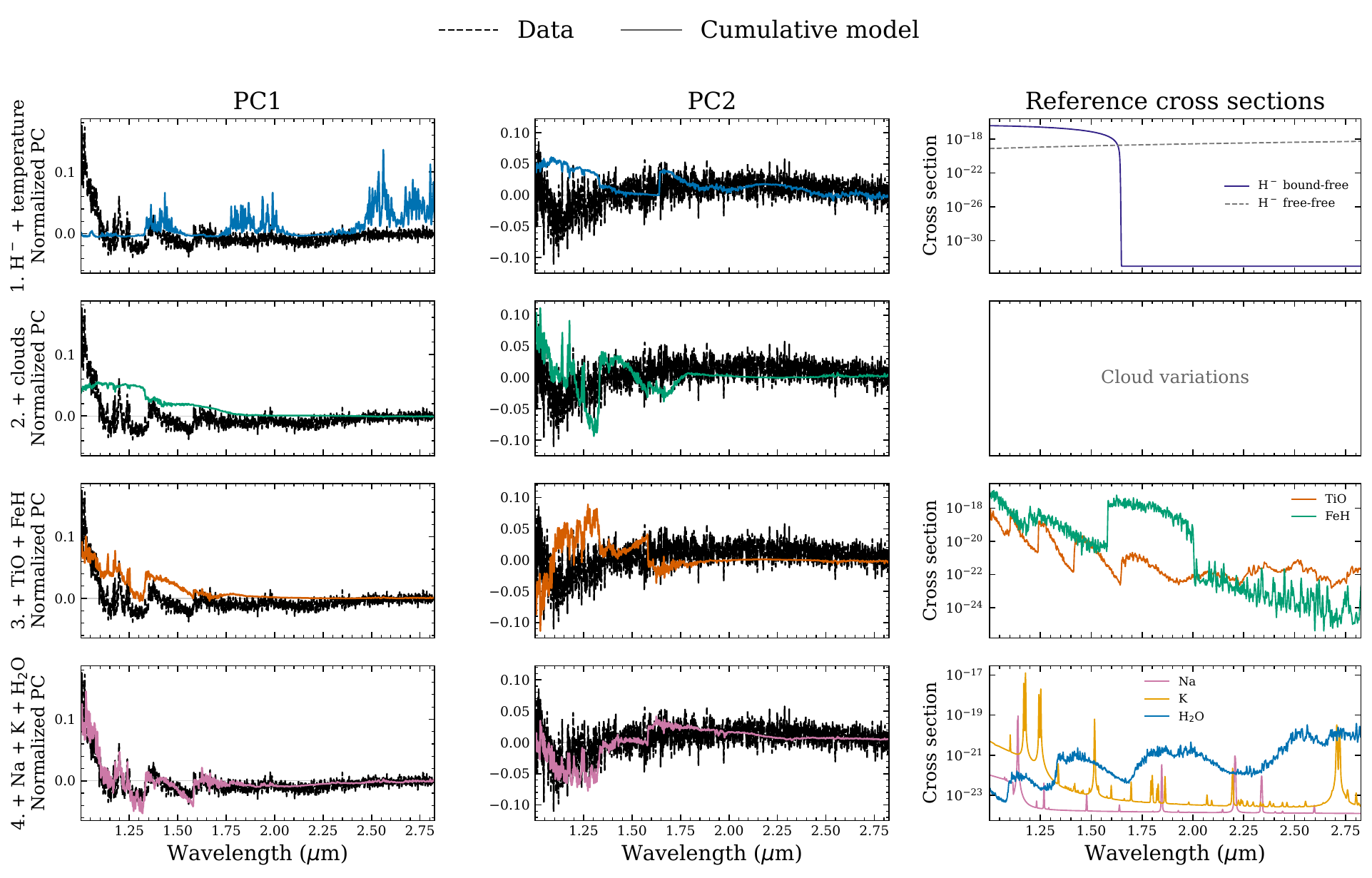}
    \caption{Comparison of the observed and modelled eigen-spectra as atmospheric variations are added cumulatively. From top to bottom, the models include $\mathrm{H}^{-}$ and temperature variations; add cloud variations; add TiO and FeH variations; and finally add Na, K, and H$_2$O variations. The left and right columns show PC1 and PC2, respectively. Dashed black lines show the observations, and solid coloured lines show the models. All stages use parameters from the same fit, with unlisted variation amplitudes set to zero; they are not independently refitted. The normalised components therefore compare spectral shapes rather than variability amplitudes. The bottom panel shows reference absorption cross sections at 2000~K and 1~bar.
}
    \label{fig:cumulative_variations}
\end{figure*}

Figure~\ref{fig:cumulative_variations} compares the observed and modelled PC1
and PC2 spectra for these cumulative configurations. The accompanying reference
cross sections indicate wavelengths at which the gas species introduced at each
stage may contribute spectral structure. These cross sections are evaluated at
a representative temperature of 2000~K and pressure of 1~bar. 

This comparison is a sensitivity experiment: the configurations were
constructed from a single fitted parameter set rather than fitted
independently. The
principal-component spectra are normalized, so the comparison primarily probes
their wavelength-dependent shapes rather than the amplitudes of the variability.

\section{Corner Plot}

\begin{figure*}
	\includegraphics[width=2.1\columnwidth]{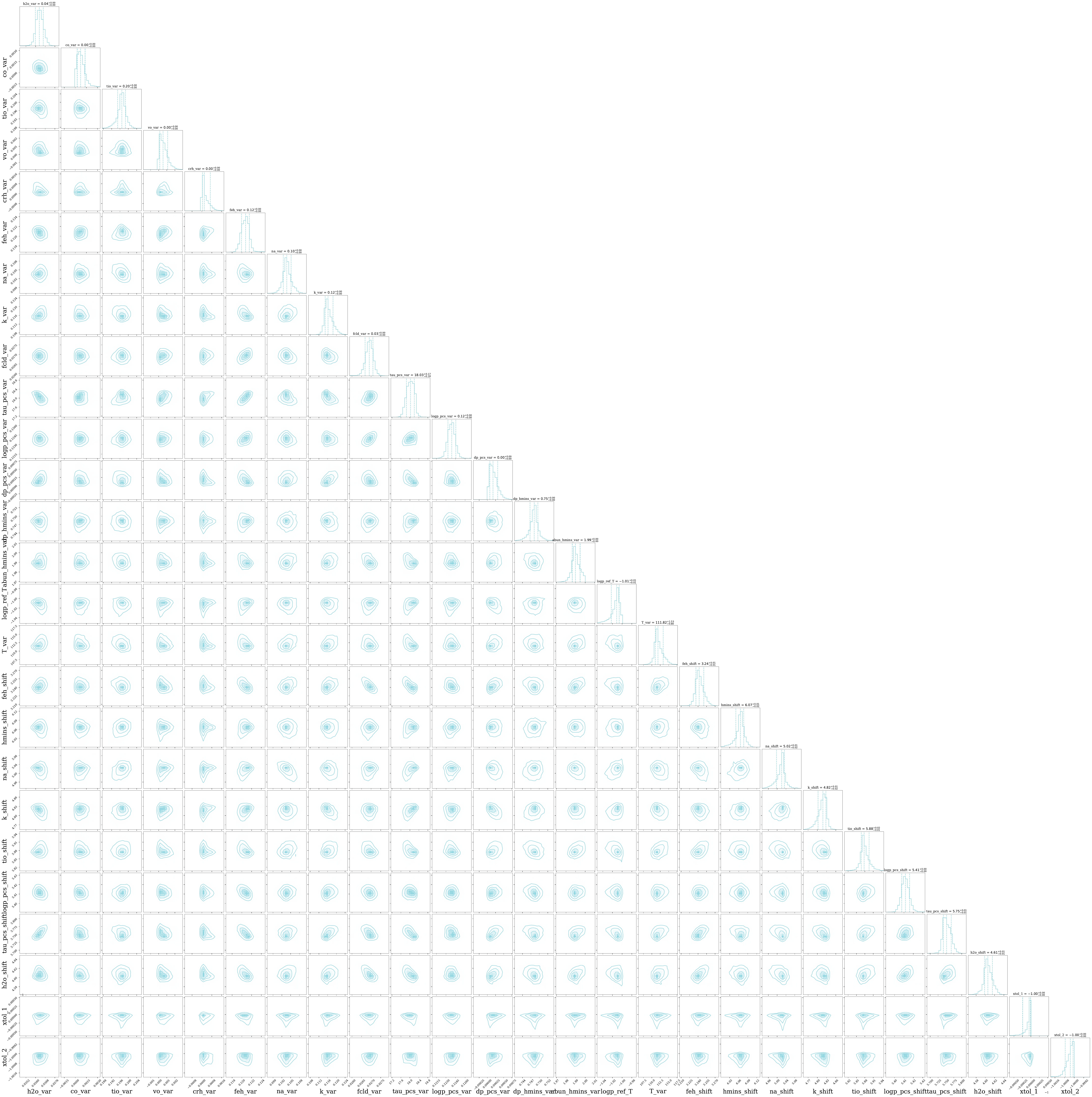}
    \caption{Corner plot of best fit model (\texttt{Both}) summarizing the posterior probability distributions of each time-variables in LSR~J1835+3259 data. On top of each histogram is the retrieved median value and $\pm 1\sigma$ range.}
    \label{fig:corner}
\end{figure*}

Figure~\ref{fig:corner} presents the marginalized posterior distributions
for the time-variable parameters in the preferred \texttt{Both} model.
The diagonal panels show the one-dimensional distributions, while the
off-diagonal panels show the joint distributions, illustrating
correlations and degeneracies among the inferred parameters.
The reported values correspond to the posterior medians, with
uncertainties defined by the 16th and 84th percentiles.

\bsp	
\label{lastpage}
\end{document}